\documentclass[acmsmall,screen,nonacm]{acmart}
\pdfoutput = 1

\AtBeginDocument{%
  }

\setcopyright{acmlicensed}
\copyrightyear{2026}
\acmYear{2026}
\acmDOI{XXXXXXX.XXXXXXX}

\acmJournal{TOSEM}
\acmVolume{0}
\acmNumber{0}
\acmMonth{12}

\usepackage{array}
\usepackage{multirow}
\usepackage{tabularx}
\usepackage{threeparttable}
\usepackage{subcaption}

\usepackage{tcolorbox}
\tcbuselibrary{skins,breakable}

\newtcolorbox{rqsummarybox}{
  enhanced,
  breakable,
  frame hidden,
  sharp corners,
  colback=teal!4!white,
  borderline west={2.5pt}{0pt}{teal!65!black},
  left=8pt, right=8pt, top=5pt, bottom=5pt,
  before skip=8pt, after skip=8pt
}

\newcounter{rqfinding}

\newcommand{\rqsummary}[1]{%
  \begin{rqsummarybox}%
    \refstepcounter{rqfinding}%
    \textbf{Finding~\therqfinding.}\enspace #1%
  \end{rqsummarybox}%
}

\usepackage{xcolor}
\usepackage{pifont}

\newcommand{\problemicon}{%
  \textcolor{orange!85!black}{\ding{115}}%
}

\newcommand{\strategyicon}{%
  \textcolor{teal!75!black}{\ding{52}}%
}

\newcommand{\defenseicon}{%
  \textcolor{red!75!black}{\ding{54}}%
}
\begin{document}

\title[Are Good First Issues Still Good for OSS Newcomers in the GenAI Era?]{Are Good First Issues Still Good for OSS Newcomers in the GenAI Era?}

\author{Shunzi Yang}
\email{michae2007@buaa.edu.cn}
\affiliation{%
  \institution{School of Computer Science and Engineering, Beihang University}
  \city{Beijing}
  \country{China}
}

\author{Shuoran Dou}
\email{18294491955@buaa.edu.cn}
\affiliation{%
  \institution{School of Computer Science and Engineering, Beihang University}
  \city{Beijing}
  \country{China}
}

\author{Xin Tan}
\email{xintan@buaa.edu.cn}
\authornote{Corresponding author.}
\affiliation{%
  \institution{School of Computer Science and Engineering, Beihang University}
  \city{Beijing}
  \country{China}
}

\begin{abstract}
Good First Issues (GFIs) are widely used by open-source software (OSS) projects to facilitate newcomer onboarding and foster sustained participation. However, the growing capabilities of generative artificial intelligence (GenAI) raise questions about whether GFIs remain effective in fulfilling this role. We investigate this question through a mixed-methods study of 437 GitHub repositories that used GFIs in both the Pre-GenAI and GenAI periods. We compare newcomer participation and contribution outcomes across the two periods and examine AI-related discussions to understand emerging challenges and community responses.
Our results reveal a growing gap between newcomer participation and contribution outcomes. Despite a 37.0\% decline in the monthly supply of newly labeled GFIs per repository, newcomer participation in GFI-related development increased, with multi-author PR competition nearly doubling. However, aggregate task completion did not improve significantly, and the acceptance advantage of newcomers' first GFI-related PRs over their Non-GFI-related PRs reversed from +4.35 to -1.24 percentage points. GFI newcomers also showed no retention advantage within repositories and remained less likely to transition to regular development tasks.
Our qualitative analysis identifies six AI-related challenges in GFI practices: low-quality AI-generated tasks, claiming noise and disorder, coding agents crowding out newcomer opportunities, increased review burden from unverified AI submissions, challenges in identifying and verifying AI contributions, and erosion of GFIs' learning value. Communities respond through three governance strategies: explicit AI usage norms, human-first task allocation, and contributor self-regulation and co-governance. However, defensive measures, such as eligibility requirements and GFI withdrawal, may also restrict genuine newcomer participation.
These findings highlight the need to rethink how OSS communities design and govern newcomer-oriented tasks to preserve their onboarding value in the GenAI era.
\end{abstract}



\maketitle

\section{Introduction}
\label{sec:introduction}

Open-source software (OSS) projects rely on the continuous recruitment and retention of contributors to sustain their development and evolution~\cite{zhou2012longterm}. However, newcomers often face substantial barriers when joining OSS projects, including difficulties in identifying suitable tasks, understanding unfamiliar codebases, learning project-specific development practices, and interacting with existing community members~\cite{steinmacher2015slr,steinmacher2015social}. These barriers may prevent newcomers from making their initial contributions or discourage further participation.

To reduce barriers to initial contributions, many OSS projects adopt the Good First Issue (GFI) mechanism, through which maintainers label issues considered suitable for newcomers~\cite{githubdocs2026labels,tan2020first}. By working on these issues, newcomers can familiarize themselves with the codebase, gain practical development experience, and establish connections with the community. Prior research has examined the use and limitations of GFIs~\cite{tan2020first}, developed approaches for identifying and recommending suitable tasks~\cite{xiao2022recgfi,xiao2023pfirec}, and investigated mentoring support during task resolution~\cite{tan2023mentoring}. The value of a GFI lies not only in getting an issue resolved, but also in helping newcomers become contributors.

Recent advances in generative artificial intelligence (GenAI) warrant a re-examination of this mechanism. Large language models (LLMs) and AI coding agents have demonstrated increasing capabilities in understanding codebases, implementing changes, and resolving real-world software issues~\cite{peng2023productivity,jimenez2024swebench,yang2024sweagent}. Although these capabilities may help newcomers overcome technical barriers, tasks traditionally intended to provide newcomers with practical development experience can increasingly be completed with substantial AI assistance or even autonomously. The reduced effort required to produce code may also encourage one-off contributions without sustained engagement in the project. Meanwhile, OSS communities have expressed growing concerns about low-quality AI-generated contributions and the associated review burden~\cite{boysel2026navigating,yang2026ban,afroz2026slop}. These developments raise questions about whether GFIs remain an effective mechanism for attracting and developing newcomers in the GenAI era.

Recent studies have begun to examine newcomer participation and onboarding practices amid the growing adoption of GenAI~\cite{hoshikawa2026longitudinal,xu2026decoupling}. Hoshikawa et al.~\cite{hoshikawa2026longitudinal} observed declining GFI availability and merge rates of newcomer GFI pull requests (PRs) over a four-year period. However, their study focused on general temporal trends rather than an explicit comparison between the Pre-GenAI and GenAI periods. Moreover, changes in GFI merge rates alone provide insufficient evidence to assess whether GFIs have become less suitable for newcomers, as Non-GFI contributions may exhibit similar trends. Beyond initial contributions, it remains unclear how the role of GFIs in supporting newcomers' sustained contributions and progression toward regular development tasks has changed, and what AI-related challenges communities encounter in managing GFIs and supporting newcomers.

To address these gaps, we conduct a mixed-methods empirical study of 437 
GitHub repositories that used GFIs in both the Pre-GenAI and GenAI periods.
We compare newcomer participation and contribution outcomes across the two periods, using newcomers' first contributions through Non-GFI tasks in the same repositories as a reference for assessing the role of GFIs. We also examine AI-related discussions surrounding GenAI-period GFIs to identify emerging challenges and community responses. Specifically, we investigate three research questions:

\textbf{RQ1 (Initial Contributions): \textit{Compared with the Pre-GenAI period, how has the role of GFIs in supporting newcomers' initial contributions changed in the GenAI period?}} 
We examine changes in GFI availability and characteristics, newcomer participation and task resolution, and the acceptance of newcomers' first pull requests (PRs). We find that the monthly supply of newly labeled GFIs per repository declined by 37.0\%, while newcomer participation increased and competition among multiple contributors for the same tasks nearly doubled (6.80\% to 13.80\%). However, newcomers' first GFI-related PRs lost their acceptance advantage over their first Non-GFI-related PRs, with the difference shifting from +4.35 to -1.24 percentage points.
  
\textbf{RQ2 (Sustained Contributions): \textit{Compared with the Pre-GenAI period, how has the role of GFIs in supporting newcomers' sustained contributions changed in the GenAI period?}} We examine whether newcomers continue contributing after their first successful contribution and whether they transition to regular development tasks. We find that GFI newcomers showed no retention advantage over other newcomers within the same repositories in either period. They also remained less likely to transition to regular development tasks, with this gap persisting across both periods. In addition, pre-PR issue assignment and initial code change size remained positively associated with subsequent contributions in both periods.
  
\textbf{RQ3 (AI-Related Challenges and Community Governance): \textit{What AI-related challenges emerge in the operation of the GFI mechanism, and how do communities address them effectively?}} 
We examine AI-related discussions associated with GenAI-period GFIs and identify six challenges: low-quality AI-generated tasks, claiming noise and disorder, coding agents crowding out newcomer opportunities, increased review burden from unverified AI submissions, challenges in identifying and verifying AI contributions, and erosion of GFIs' learning value. We further identify three governance strategies that help preserve GFI effectiveness: explicit AI usage norms, human-first task allocation, and contributor self-regulation and co-governance. In contrast, defensive measures, such as eligibility requirements and GFI withdrawal, may inadvertently restrict genuine newcomer participation.

Taken together, these findings indicate that 
GFIs continue to attract newcomer participation, but their relative advantage in initial contribution acceptance has eroded, their limitations in fostering sustained contributions persist, and AI-related coordination and quality frictions now threaten their core onboarding purpose. Preserving GFIs in the GenAI era requires shifting focus from merely curating technically simple tasks to safeguarding allocation order, human--AI boundaries, and verifiable learning feedback.

This paper makes the following contributions:
\begin{enumerate}
  \item 
  A large-scale dataset of 105,472 GFIs and 181,771 newcomers across 437 GitHub repositories.
  \item 
  A longitudinal analysis of changes in GFI effectiveness in supporting initial and sustained newcomer contributions from the Pre-GenAI to the GenAI period.
  \item  A qualitative analysis of emerging AI-related challenges in GFI practices and corresponding community responses.
  \item Practical implications for adapting GFI practices to support newcomer onboarding.
\end{enumerate}

The remainder of this paper is organized as follows. Section~\ref{sec:related_work} reviews related work. Section~\ref{sec:study_design} presents the study design and dataset construction. Sections~\ref{sec:rq1}, \ref{sec:rq2}, and \ref{sec:rq3} report the methods and results for RQ1, RQ2, and RQ3, respectively. Section~\ref{sec:discussion} discusses our findings across the three research questions, and Section~\ref{sec:implications} outlines practical and research implications. Section~\ref{sec:threats} examines threats to validity, and Section~\ref{sec:conclusion} concludes the paper.

\section{Related Work}
\label{sec:related_work}


\subsection{Newcomer Onboarding in OSS}
\label{sec:rw_onboarding}

Newcomers to OSS projects face various technical and social barriers. Through a systematic literature review, Steinmacher et al.~\cite{steinmacher2015slr} classified newcomer barriers into five categories: social interaction, newcomers' previous knowledge, finding a way to start, documentation, and technical hurdles. In a subsequent empirical study, Steinmacher et al.~\cite{steinmacher2015social} identified 58 barriers to first contributions, including 13 social barriers such as unanswered questions, delayed responses, unfriendly attitudes, and overly technical explanations.

Mentoring is a common practice for supporting newcomer onboarding. Fagerholm et al.~\cite{fagerholm2014role} found that mentored newcomers became active more quickly and that project size and maturity also influenced onboarding outcomes. Feng et al.~\cite{feng2022implicit} found that 27.41\% of PRs across 37 Apache projects involved implicit mentoring, suggesting that newcomers can also receive guidance through everyday development activities. However, mentoring requires considerable effort from existing contributors. Balali et al.~\cite{balali2018barriers} identified 44 barriers in OSS mentoring, including managing large numbers of newcomers, time management, and identifying suitable starter tasks.

Steinmacher et al.~\cite{steinmacher2019letmein} recommended several practices to facilitate newcomer onboarding, including timely and welcoming responses, clear contribution documentation, accessible mentors, and lists of newcomer-friendly tasks. GFIs are a widely adopted mechanism for implementing the last of these practices.

\subsection{Good First Issue Mechanisms in OSS}
\label{sec:rw_gfi}

Despite the widespread adoption of GFIs, prior studies have identified several limitations of this mechanism. Tan et al.~\cite{tan2020first} analyzed GFIs in 816 popular OSS projects and found that GFIs take longer to resolve than regular issues, 40.9\% are not resolved by newcomers, and 31.2\% of newcomers who attempt a GFI fail. Moreover, 58.4\% of successful resolvers remain one-time contributors. The study identified eight causes of failure, including insufficient task supply, mislabeling, competition for tasks, and lack of guidance. Alderliesten and Zaidman~\cite{alderliesten2021initial} similarly found that existing contributors resolve more GFIs than newcomers (39.6\% vs.\ 32.5\%). They also observed that maintainers tend to label bug fixes as GFIs, whereas newcomers are more likely to make their first contributions through documentation changes.

Other studies have examined the difficulties in identifying suitable tasks for newcomers. Balali et al.~\cite{balali2020recommending} found that mentors face challenges in assessing task complexity, estimating completion time, finding newcomer-friendly tasks, and matching tasks to newcomers' backgrounds. Santos et al.~\cite{santos2022hits} conducted a study with 154 undergraduate students and found that participants struggled to identify the skills required to resolve issues from issue descriptions and project knowledge (F-measure of 0.37 against professionals).

Prior work has also examined the relationship between GFIs and newcomer contribution outcomes. Horiguchi et al.~\cite{horiguchi2021onboarding} suggested in a preliminary analysis that bug-related GFIs may encourage newcomers to continue contributing after resolving a GFI, whereas documentation-related GFIs are unlikely to support onboarding. Tan et al.~\cite{tan2023mentoring} found that approximately 70\% of GFIs involve expert participation, with expert guidance positively associated with task completion but negatively associated with newcomer retention. Turzo et al.~\cite{turzo2025first} found that the positive association between GFIs and first-patch acceptance varies with project activity.

To address the limitations of manual GFI labeling, several studies have explored automated GFI identification and recommendation. Huang et al.~\cite{huang2021characterizing} predicted GFI labels using features related to issue description clarity, and required skills. Given the scarcity and inaccuracy of manual GFI labels, Xiao et al.~\cite{xiao2022recgfi} proposed RecGFI, which learns from issues previously resolved by newcomers rather than manually labeled GFIs. He et al.~\cite{he2022gfibot} subsequently developed GFI-Bot to automate GFI identification and labeling on GitHub. To account for individual differences among newcomers, Xiao et al.~\cite{xiao2023pfirec} proposed PFIRec, a personalized recommendation approach that considers newcomers' expertise, OSS experience, activity, and sentiment. 

Taken together, prior studies on GFI effectiveness and recommendation were largely conducted before the widespread adoption of GenAI. More recently, Hoshikawa et al.~\cite{hoshikawa2026longitudinal} conducted a longitudinal study of 37 popular GitHub repositories from 2021 to 2025. They observed a decline in the proportion of issues labeled as GFIs starting in January 2024 and a decrease in newcomer GFI PR merge rates from 61.9\% to 42.2\%, while the proportion of GFIs addressed by newcomers remained stable at around 27\%. However, how the effectiveness of GFIs in supporting newcomers' initial contributions and sustained participation has changed in the GenAI era remains unclear. Our study addresses this gap through a large-scale longitudinal comparison of the Pre-GenAI and GenAI periods and further examines emerging challenges in GFI practices.

\subsection{GenAI Impacts on OSS Development and Community Governance}
\label{sec:rw_genai}

GenAI offers new opportunities for supporting novice programmers but also raises concerns about their learning and code comprehension. Peng et al.~\cite{peng2023productivity} found that GitHub Copilot reduced programming task completion time by 55.8\%, with greater benefits for less experienced developers. In the context of OSS onboarding, Tan et al.~\cite{tan2025aimentor} identified 32 design strategies for an AI mentor (OSSerCopilot) through participatory design, including personalized project recommendation and issue difficulty assessment. However, faster task completion does not necessarily lead to better code comprehension. Nam et al.~\cite{nam2024llm} observed that some developers delegated code understanding to LLMs, while Prather et al.~\cite{prather2024widening} found that GenAI could widen the gap between novice programmers and create an ''illusion of competence'' among struggling learners.

At the project level, recent studies have examined how AI-assisted development affects code quality and developer collaboration. He et al.~\cite{he2026speed} found that Cursor adoption improved short-term development velocity but increased code complexity and static analysis warnings over time. Song et al.~\cite{song2026copilot} found that GitHub Copilot increased code contributions but also increased coordination time by 8\%, with peripheral developers experiencing smaller productivity gains and greater coordination overhead than core developers.

Recent studies have also examined the impact of GenAI on newcomer participation and community governance. Afroz et al.~\cite{afroz2026slop} found that low-quality AI-generated contributions increased maintainer workload and reduced PR merge rates for one-time contributors by 18.18\% relative to a counterfactual, prompting some projects to restrict or discontinue newcomer onboarding practices such as GFIs. In contrast, Xu et al.~\cite{xu2026decoupling} found no significant decline in newcomer inflows or six-month retention following AI coding agent adoption, despite increased code complexity.

These studies highlight both the opportunities and challenges that GenAI introduces for OSS development and newcomer participation. However, its implications for established newcomer onboarding mechanisms such as GFIs remain insufficiently understood.
\section{Study Design and Data Collection}
\label{sec:study_design}

This section presents an overview of our study design, describes the dataset construction process, and introduces the operational definitions used in our analysis.

\subsection{Study Overview}
\label{sec:overall_design}

\begin{figure}[t]
  \centering
  \includegraphics[width=0.8\linewidth]{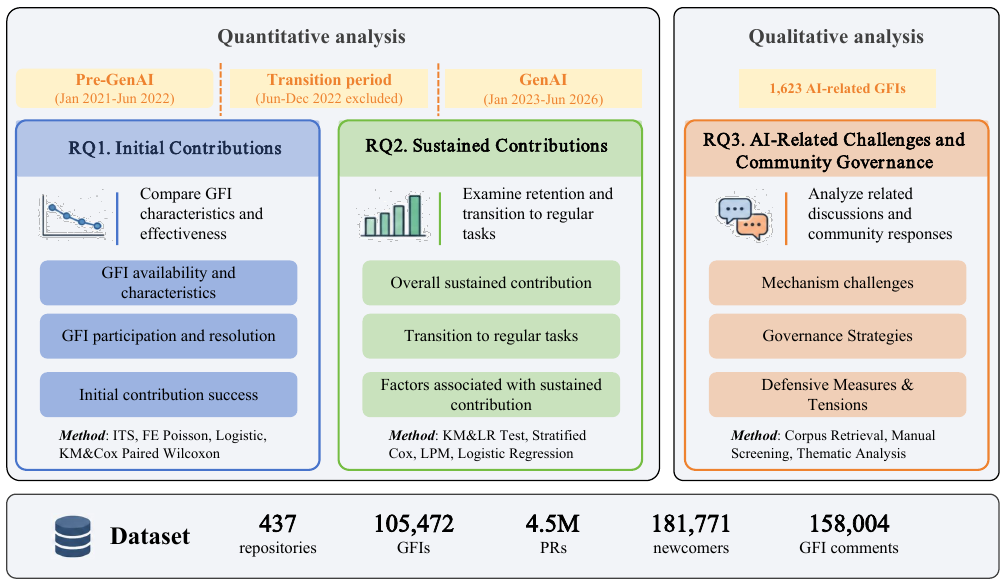}
  \caption{Overview of the study design.} 
  \Description{Three-tier flow diagram of the study design. The top box, Data source, shows the GitHub GFI candidate pool of 216,342 GFIs across 64,879 repositories. The middle box, Data selection and collection, shows filtering by activity, scale, GFI use, and software verification to 437 repositories containing 105,472 GFIs, 4.5M PRs, 181,771 newcomers, and 158,004 GFI comments. Below, the workflow branches into three columns: Initial contributions (62,101 GFIs and 52,835 newcomers' first PRs, covering GFI availability and characteristics, GFI participation and resolution, and First-PR Acceptance), Sustained contributions (40,071 newcomers after their first merge, covering Subsequent Contributions, Regular-Task Transition, and First Experience and Retention), and AI-related challenges (36,910 GenAI-period GFIs narrowed to 1,623 AI-related GFIs, covering Mechanism Challenges and Community Responses).}
  \label{fig:study_overview}
\end{figure}

We adopt a mixed-methods design to examine how the effectiveness of GFIs in supporting newcomer onboarding has changed between the Pre-GenAI and GenAI periods and to understand emerging AI-related challenges and community responses. Figure~\ref{fig:study_overview} presents an overview of our study design.

For the quantitative analysis (RQ1 and RQ2), we conduct a longitudinal study of 437 OSS repositories that remained active and used GFIs in both periods. We evaluate GFI effectiveness at two stages of newcomer onboarding, using newcomers contributing through Non-GFI tasks in the same repositories as a comparison group. For initial contributions (RQ1, Section~\ref{sec:rq1}), we examine changes in GFI availability and characteristics, GFI participation and resolution, and initial contribution success. In particular, we compare the acceptance rates of newcomers' first GFI and Non-GFI PRs across the two periods. For sustained contributions (RQ2, Section~\ref{sec:rq2}), we follow newcomers after their first effective merge to examine their subsequent contributions and progression toward regular development tasks. We also investigate the relationship between newcomers' initial GFI contribution experiences and subsequent retention across the two periods.

For the qualitative analysis (RQ3), we examine AI-related discussions to identify emerging challenges in GFI practices and community responses. In a preliminary analysis of 1,344 randomly sampled GFIs from 84 repositories in the GenAI period, only 1.6\% contained AI-related discussions. To obtain a broader set of relevant cases, we conduct a targeted search across all 36,910 GFIs in the GenAI period, followed by manual relevance screening and reflexive thematic analysis.

\subsection{Dataset Construction}
\label{sec:dataset}

This subsection describes our repository screening criteria, data collection pipeline, and dataset characteristics; the specific analytical methods for each RQ are presented in Sections~\ref{sec:rq1}--\ref{sec:rq3}.

\subsubsection{Repository Screening}
\label{sec:screening}

GitHub hosts many personal practice projects, inactive repositories, and non-software projects~\cite{kalliamvakou2014promises}. To construct a dataset suitable for longitudinal comparison, we first identified candidate repositories and then applied a set of selection criteria.

To identify repositories that had adopted the GFI mechanism before the widespread use of GenAI, we used the GitHub API to retrieve public issues with the \texttt{good first issue} label created between January 1, 2021 and June 30, 2022 (the Pre-GenAI period). The rationale for defining the study periods is detailed in Section~\ref{sec:eras}. In total, we collected 216,342 issues from 64,879 candidate repositories.

Following prior studies on OSS repository selection~\cite{munaiah2017curating,xiao2022recgfi}, we selected public, non-fork, non-archived, and non-mirror repositories created before January 1, 2021, with more than 100 stars, 5 forks, 10 open issues, and 5 contributors.
To ensure sufficient GFI usage and sustained project activity for longitudinal comparison, we required each repository to have at least 15 GFIs in each study period~\cite{tan2023mentoring} and at least 25 newly created PRs in every six-month interval of both periods, adapting the 50 PRs/year activity criterion of Hoshikawa et al.~\cite{hoshikawa2026longitudinal}.
After applying these criteria, 454 repositories remained. We then manually examined each repository to exclude non-software projects, such as documentation websites, datasets, books, and curated lists. This process excluded 17 repositories, resulting in a final sample of 437 OSS repositories. 

The selected repositories have a median of 6,112 stars (IQR: 1,429--16,129; range: 102--194,223). The five most common primary programming languages are Go (18.1\%), Python (16.5\%), TypeScript (14.6\%), C++ (9.2\%), and Java (8.9\%), accounting for 67.3\% of the repositories.

\subsubsection{Data Collection}
\label{sec:data_collection}

For the 437 selected repositories, we collected repository metadata, issues, PRs, labeling events, and discussion comments using the GitHub REST and GraphQL APIs, and obtained default-branch commit histories through local Git clones.

Our dataset contains 4,508,788 PRs, 8,588,396 commits, 865,897 issue--PR links, and 105,472 GFIs, of which 25,191 were labeled in the Pre-GenAI period and 36,910 in the GenAI period. We identified 181,771 newcomers across the two study periods, regardless of whether their contributions were accepted. For the qualitative analysis, we collected issue descriptions and 158,004 discussion comments associated with the 36,910 GFIs in the GenAI period, together with 33,188 linked PRs.

\subsection{Operational Definitions}
\label{sec:definitions}

\subsubsection{Study Periods and Observation Windows}
\label{sec:eras}

Our study covers the period from January 1, 2021 to June 30, 2026. We divide the observation period into three intervals: the \textbf{Pre-GenAI period} (January 2021--June 2022, 18 months), the \textbf{transition period} (July--December 2022, 6 months), and the \textbf{GenAI period} (January 2023--June 2026, 42 months). The transition period is excluded from our primary comparisons.

This temporal division is based on two major milestones in GenAI adoption: the general availability of GitHub Copilot on June 21, 2022, and the release of ChatGPT on November 30, 2022. These milestones have been used to define study periods in prior empirical studies of GenAI adoption~\cite{song2026copilot,delriochanona2024llm,burtch2024consequences}. Given the gradual adoption of these tools, we designate the second half of 2022 as a transition period, following similar practices in prior work~\cite{ibrahim2026reddit}. We use January 2023 as the start of the GenAI period, consistent with recent empirical studies of OSS development in the GenAI era~\cite{hoshikawa2026longitudinal,ibrahim2026chance}.

We assign observations to study periods based on the events relevant to each analysis. For example, GFI-level analyses use the initial GFI labeling date, whereas the first-PR acceptance analysis uses the creation date of a newcomer's first PR. For the sustained contribution analysis, we assign newcomers to study periods based on their first effective merge date and track their subsequent contributions within 180 and 365 days of that date, following prior studies on OSS developer retention and disengagement~\cite{lin2017turnover,calefato2022inactivity,avelino2019abandonment,qiu2019social,zhou2012longterm}. The qualitative analysis focuses on GFIs in the GenAI period.

\subsubsection{Core Concepts}
\label{sec:core_concepts}

We define the following core concepts used throughout this study.

  \textbf{Good First Issue (GFI).} GitHub encourages projects to label newcomer-suitable tasks with \texttt{good first issue}~\cite{githubdocs2026labels}. We classify an issue as a GFI if its timeline contains a \texttt{LabeledEvent} adding the \texttt{good first issue} label. 

  \textbf{Newcomer.} 
  A contributor with no prior commits on the default branch of the target repository. This definition adapts the commit-based newcomer identification approach of Tan et al.~\cite{tan2020first} by adopting a stricter threshold of zero prior commits.

  \textbf{Bot.} An account whose GitHub account type is labeled \texttt{Bot}~\cite{chidambaram2024rabbit}. Section~\ref{sec:rq3} further distinguishes regular automation bots from AI coding agent accounts.
  
  \textbf{Effective Merge.} Following Gousios et al.'s approach to detecting merges occurring outside GitHub's merge button~\cite{gousios2014pullbased}, a PR is counted as effectively merged if, before the observation cutoff, it satisfies any of three criteria: (1) its merge commit appears in the default branch history; (2) its status is merged and its target branch is the default branch; or (3) its status is closed, yet a commit on the default branch explicitly references the PR number. 

  \textbf{Issue--PR Linking.} Constructed as the deduplicated union of four sources: PR-side \texttt{closingIssues\allowbreak References}, issue-side linked PRs (including manual links~\cite{githubdocs2026linking}), issue closed-by-PR events, and \texttt{Connected\allowbreak Event}. When multiple PRs link to the same issue, primary attribution is assigned to the latest effectively merged PR.


\section{RQ1: Initial Contributions}
\label{sec:rq1}

This section investigates how the role of GFIs in supporting newcomers' initial contributions changed between the Pre-GenAI and GenAI periods. All analyses in this section are quantitative.

\subsection{Methods}
\label{sec:rq1_method}

The effectiveness of GFIs in supporting initial contributions depends on whether projects provide suitable tasks, whether newcomers can participate in and resolve these tasks, and whether their contributions are accepted. Accordingly, we examine three complementary aspects of GFI effectiveness:

\begin{enumerate}
  \item \textbf{GFI availability and characteristics (Section~\ref{sec:rq1_supply_method}):} We examine whether projects continue to provide comparable GFI opportunities and whether the characteristics of these tasks have changed in the GenAI period.

  \item \textbf{GFI participation and resolution (Section~\ref{sec:rq1_participation_method}):} We examine changes in newcomer participation, task competition, discussion dynamics, and task resolution to understand how newcomers engage with GFIs.

  \item \textbf{Initial contribution success (Section~\ref{sec:rq1_acceptance_method}):} To distinguish GFI-specific changes from broader changes in contribution acceptance, we compare the acceptance rates of newcomers' first GFI and Non-GFI PRs within the same repositories across the two periods.
\end{enumerate}

\subsubsection{GFI Availability and Characteristics}
\label{sec:rq1_supply_method}

\paragraph{GFI Availability.}
To examine whether GFI availability experienced an abrupt change or a gradual decline during the GenAI period, while accounting for fluctuations in overall issue volume and cross-repository differences, we employ two complementary models. First, we fit a monthly aggregate interrupted time-series (ITS) model using ordinary least squares (OLS), based on 60 monthly observations (18 Pre-GenAI months and 42 GenAI months, excluding the six-month transition period). The dependent variable, $S_t$, represents the aggregate proportion of newly created issues labeled as GFIs in month $t$, where $t \in \{0,\dots,17,24,\dots,65\}$. The model is specified as
\begin{equation}
  S_t = \beta_0 + \beta_1 t + \beta_2 \text{GenAI}_t + \beta_3 t_{\text{since},t} + \varepsilon_t,
  \label{eq:its}
\end{equation}
where $\text{GenAI}_t$ indicates whether month $t$ belongs to the GenAI period, and $t_{\text{since},t} = \max(0, t - 24)$ represents the number of months since the beginning of the GenAI period. Here, $\beta_1$ captures the pre-GenAI time trend, $\beta_2$ estimates the level change at the beginning of the GenAI period, and $\beta_3$ captures the change in the time trend. We use Newey--West heteroskedasticity- and autocorrelation-consistent standard errors with a lag of 3 (HAC3).

Second, to account for differences in repository activity and examine changes in GFI supply at the repository level, we fit a repository fixed-effects Poisson regression. This model uses 25,760 valid repository-month observations from 435 repositories with at least one month containing newly created issues. 
The dependent variable, $C_{r,t}$, is the number of newly created issues labeled as GFIs in repository $r$ during month $t$, with the number of newly created issues serving as the exposure offset. The model is specified as
\begin{equation}
  \ln E[C_{r,t}] = \alpha_r + \ln(\text{new\_issues}_{r,t}) + \beta_1 t + \beta_2 \text{GenAI}_t + \beta_3 t_{\text{since},t},
  \label{eq:poisson}
\end{equation}
where $\alpha_r$ represents repository fixed effects. We use repository-clustered robust standard errors to account for within-repository dependence and potential variance misspecification, and report rate ratios (RR) to facilitate interpretation.

\paragraph{Task Characteristics.}
To assess whether cross-period changes in newcomer acceptance may be associated with shifts in the types and implementation characteristics of tasks labeled as GFIs, we compare task characteristics across the two periods. We classify 62,101 GFIs from both periods into nine categories (\emph{feature}, \emph{bug}, \emph{documentation}, \emph{test}, \emph{refactor}, \emph{maintenance}, \emph{support}, \emph{other}, and \emph{unknown}) using prioritized keyword-based rules applied to issue labels and titles, with issue bodies used only as a fallback for the \emph{documentation}, \emph{bug}, and \emph{other} categories. These categories cover common software development and maintenance activities examined in prior work \cite{herzig2013s,herbold2020feasibility}. We use Pearson's $\chi^2$ test to examine whether the distribution of GFI task categories differs between the two periods. To examine task implementation characteristics, we fit four separate repository fixed-effects OLS models, using the GenAI period indicator as the independent variable and the $\ln(1+y)$-transformed values of lines changed, files modified, commit count, and revision rounds as dependent variables. This analysis covers 32,994 resolved GFIs with identifiable primary resolving PRs.

\subsubsection{GFI Participation and Resolution}
\label{sec:rq1_participation_method}

\paragraph{Newcomer Participation and Task Competition.}
Newcomer participation and competition for GFI tasks may evolve differently across the two periods. Increased newcomer participation does not necessarily translate into more opportunities for individual newcomers, as multiple contributors may pursue the same tasks. To examine these dynamics, we measure newcomer participation and task competition across all valid GFIs (Pre: 25,191; GenAI: 36,910). Because GitHub issues are often labeled as GFIs retroactively after creation~\cite{xiao2022recgfi}, we anchor our timeline at the initial GFI labeling event and consider only non-bot PRs submitted after GFI labeling (filtering out pre-labeling PRs). Specifically, newcomer participation is measured as the proportion of GFIs whose first PR is submitted by a newcomer, while task competition is measured as the proportion receiving PRs from at least two distinct authors. We further examine newcomer resolution shares among non-bot resolved GFIs (Pre: 13,534; GenAI: 20,081) and all valid GFIs. To account for right censoring, we compare effective-merge and closed-without-merge rates within a uniform 365-day follow-up window (Pre: 25,191; GenAI: 28,643). Because cross-period comparisons at the GFI level can reflect shifts in repository composition or be dominated by high-volume projects, we use three complementary statistical tests. Repository-clustered logistic regression estimates pooled ecosystem-level odds ratios, repository fixed-effects linear probability models (LPM) isolate within-repository percentage-point changes, and within-repository paired Wilcoxon signed-rank tests (restricted to repositories with $\geq 10$ GFIs per period) weight each repository equally to verify that observed shifts hold broadly across projects.

\paragraph{First Response.}
Timely responses from project members can provide important guidance to newcomers~\cite{tan2023mentoring}, while the identity of the first responder helps characterize the support newcomers receive. We therefore examine both the time to first response and the first responder's repository affiliation. Because newcomers can only recognize an issue as a GFI after it receives the label, and GitHub issues are often labeled retroactively after prior discussion or implementation attempts~\cite{xiao2022recgfi}, measuring response dynamics on issues with pre-labeling activity conflates ordinary pre-triage discussion with post-labeling GFI engagement. Following timeline-anchored event reconstruction~\cite{xiao2022recgfi}, we anchor observation at the initial GFI labeling event and remove all GFI issues that already received any comment (20,040 issues) or linked PR (1,483 issues) prior to labeling (20,604 issues removed in total), along with 76 issues closed before labeling, 1 deleted issue, and 1 issue whose fetched comment page ended prior to labeling. This yields $n = 41{,}419$ clean GFIs across all 437 repositories (Pre: 16,953; GenAI: 24,466). We define the first response as the earliest non-bot comment posted by someone other than the issue author after GFI labeling, with observations right-censored at issue closure or the study cutoff (June 30, 2026). We use three complementary survival methods: Kaplan--Meier curves estimate right-censored cumulative response probabilities and median wait times, log-rank tests compare pooled response curves across periods, and Cox proportional-hazards models with repository-clustered standard errors (both unstratified and repository-stratified) estimate hazard ratios while controlling for cross-repository heterogeneity. We also compare the first responders' GitHub author-association categories, particularly \texttt{NONE} and project-affiliated roles (\texttt{OWNER}, \texttt{MEMBER}, and \texttt{COLLABORATOR}).

\subsubsection{Initial Contribution Success}
\label{sec:rq1_acceptance_method}


To assess whether GFIs continued to help newcomers make a successful first contribution in the GenAI period, we compare acceptance rates for newcomers' first PRs linked to GFIs and Non-GFIs and examine how this gap changed between periods.
We start with 181,771 newcomers across the Pre-GenAI and GenAI periods. We retain first PRs explicitly linked to a valid issue in the corresponding period and exclude PRs still open at the study cutoff or linked to issues first labeled as GFIs after PR creation. The resulting sample comprises 52,835 first PRs across 435 repositories. The Pre-GenAI period includes 4,883 GFI PRs and 9,459 Non-GFI PRs, and the GenAI period includes 11,685 GFI PRs and 26,808 Non-GFI PRs.
The outcome $Y_i$ equals 1 if PR $i$ achieved an effective merge and 0 otherwise. We fit three progressive logistic regression models with a $\text{GFI}_i \times \text{GenAI}_i$ interaction and repository-clustered robust standard errors to assess stability across unadjusted, covariate-controlled, and within-repository specifications:
\begin{itemize}
  \item \textbf{M1 (Unadjusted Logistic Model):}
  \begin{equation}
    \text{logit}\big(P(Y_i = 1)\big) = \beta_0 + \beta_1 \text{GFI}_i + \beta_2 \text{GenAI}_i + \beta_3 (\text{GFI}_i \times \text{GenAI}_i),
    \label{eq:rq1_m1}
  \end{equation}
  estimated across all $n = 52{,}835$ first PRs (435 repositories). Here, $\beta_1$ captures the Pre-GenAI acceptance difference between GFI and Non-GFI first PRs, and $\beta_3$ captures how this relative advantage changed in the GenAI period.
  \item \textbf{M2 (Logistic Model Controlling for Change Size and Project Popularity):} Adds PR code change size $\ln(1 + \text{change\_size}_i)$ and monthly repository stars $\ln(1 + \text{stars}_{r(i),m(i)})$ (imputing missing continuous values by sample median; $n = 52{,}835$ across 435 repositories).
  \item \textbf{M3 (Repository Fixed-Effects Logistic Model):} Adds repository fixed effects $\alpha_{r(i)}$ and $\ln(1 + \text{change\_size}_i)$ to control for time-invariant repository heterogeneity (such as baseline project size and review standards). Monthly cumulative stars are omitted from the primary fixed-effects specification because cumulative stars grow monotonically over time within repositories and are collinear with the period indicator. Because fixed-effects logistic estimation requires within-repository outcome variation, 13 repositories in which all observed first PRs were either merged or rejected (498 PRs) are excluded, yielding $n = 52{,}337$ first PRs across 422 repositories.
\end{itemize}

We conduct both specification and sample/measurement robustness checks: (1) adding monthly $\ln(1 + \text{stars}_{r(i),m(i)})$ to M3 ($n = 52{,}337$); (2) estimating a repository fixed-effects linear probability model (LPM, $n = 52{,}835$ across all 435 repositories) to verify percentage-point risk-difference shifts without the scale dependence of nonlinear interaction terms; (3) re-estimating M1 on the merged-only subset ($n = 38{,}147$) to quantify survivorship bias when unmerged attempts are omitted; and (4) re-estimating M2 after excluding PRs matched only via commit PR-number references with landing lag $> 365$ days ($n = 52{,}832$) or excluding all commit-referenced merges ($n = 52{,}056$) to test sensitivity to merge-detection rules. Model explanatory fit ($R^2$, adjusted $R^2$, within-$R^2$, and McFadden's pseudo-$R^2$) and specification diagnostics (Durbin--Watson autocorrelation statistic and Pearson $\chi^2$/df overdispersion ratio, as applicable) are reported in the corresponding table notes.

\subsection{Results}
\label{sec:rq1_results}

\subsubsection{Changes in GFI Availability and Characteristics}
\label{sec:rq1_supply_results}

\begin{figure}[t]
  \centering
  \includegraphics[width=0.7\linewidth]{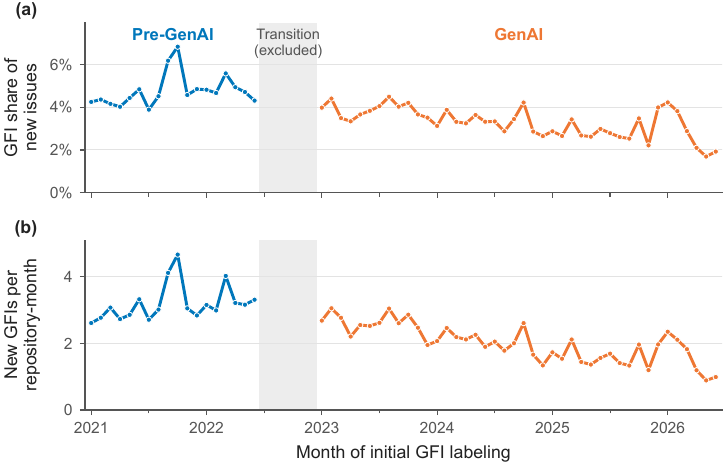}
  \caption{Monthly GFI supply across the 437 repositories: (a) share of newly labeled GFIs among newly created issues; (b) mean newly labeled GFIs per repository--month. The shaded band marks the excluded transition period (2022-07 to 2022-12).}
  \label{fig:rq1_supply}
  \Description{Two stacked monthly time-series line plots, panels (a) and (b), from January 2021 to June 2026, with Pre-GenAI months in blue, GenAI months in orange, and a gray band for the excluded transition period from July 2022 to December 2022, where no values are plotted. Panel (a) shows the monthly GFI share of new issues fluctuating between about 4\% and 7\% in the Pre-GenAI period and trending downward from roughly 4.4\% in early 2023 to below 2\% in 2026. Panel (b) shows newly labeled GFIs per repository-month declining from roughly 2.6--4.7 in the Pre-GenAI period to roughly 1.0--2.3 by 2026.}
\end{figure}

Figure~\ref{fig:rq1_supply} shows a decline in GFI availability during the GenAI period. The monthly GFI share fluctuated between about 4\% and 7\% in the Pre-GenAI period, then trended downward from roughly 4.4\% in early 2023 to below 2\% in 2026 (panel~a). The mean number of newly labeled GFIs per valid repository--month followed a similar downward trend (panel~b). 

\begin{table}[t]
  \centering
  \footnotesize
  \setlength{\tabcolsep}{3.5pt}
  \begin{threeparttable}
    \caption{GFI Availability in the Pre-GenAI and GenAI Periods}
    \label{tab:rq1_supply}
    \begin{tabularx}{0.9\linewidth}{@{}>{\raggedright\arraybackslash}X rr@{}}
      \toprule
      \textbf{Descriptive statistics} & \textbf{Pre-GenAI} & \textbf{GenAI} \\
      \midrule
      Newly labeled GFIs / newly created issues
        & 4.75\% & 3.31\% \\
      Mean newly labeled GFIs per valid repository--month
        & 3.24 & 2.04 \\
      Median repository-level GFI share (IQR)
        & 6.88\% (3.74--11.97\%) & 4.61\% (2.38--8.51\%) \\
      \midrule
      \textbf{Model estimates} & \textbf{Estimate [95\% CI]} & \textbf{$p$-value} \\
      \midrule
      \multicolumn{3}{@{}l}{\emph{Aggregate interrupted time series (ITS)}} \\
      Level change at the start of the GenAI period (pp)
        & $\mathbf{-1.42}$ [$-2.31$, $-0.53$] & \textbf{0.0017} \\
      Change in monthly trend (pp/month)
        & $\mathbf{-0.078}$ [$-0.127$, $-0.029$] & \textbf{0.0019} \\
      \addlinespace
      \multicolumn{3}{@{}l}{\emph{Poisson regression with repository fixed effects}} \\
      Level change at the start of the GenAI period (RR)
        & \textbf{0.7601} [0.6346, 0.9104] & \textbf{0.0029} \\
      Ratio of monthly rate ratios (GenAI to Pre-GenAI)
        & \textbf{0.9831} [0.9730, 0.9934] & \textbf{0.0014} \\
      \bottomrule
    \end{tabularx}
    \begin{tablenotes}[flushleft]\footnotesize
      \item \emph{Notes.} IQR = interquartile range, CI = confidence interval,
        pp = percentage points, and RR = rate ratio. Level changes are
        measured relative to the Pre-GenAI trend extrapolated to the start
        of the GenAI period.
      \item \emph{ITS.} We fit the model by ordinary least squares over
        60 months using Newey--West standard errors with lag 3.
        The Pre-GenAI slope was $+0.042$~pp/month ($p = 0.0654$).
        $R^2 = 0.6382$, adjusted $R^2 = 0.6188$, $F = 32.92$
        ($p = 2.12 \times 10^{-12}$), and Durbin--Watson statistic $= 1.333$.
      \item \emph{Poisson.} The model uses 25,760 repository--months
        across 435 repositories, with $\ln(\text{new\_issues})$ as the
        offset and standard errors clustered by repository.
        The Pre-GenAI monthly RR was 1.0081 ($p = 0.0804$).
        McFadden's pseudo-$R^2 = 0.3656$ and Pearson $\chi^2$/df $= 4.944$
        (indicating count overdispersion).
    \end{tablenotes}
  \end{threeparttable}
\end{table}

Table~\ref{tab:rq1_supply} summarizes GFI availability in the Pre-GenAI and GenAI periods and reports the regression estimates.
The overall ratio of newly labeled GFIs to newly created issues fell from 4.75\% in the Pre-GenAI period to 3.31\% in the GenAI period; mean newly labeled GFIs per valid repository--month dropped from 3.24 to 2.04; and median within-repository GFI share decreased from 6.88\% to 4.61\%. 
Neither the ITS OLS model nor the repository fixed-effects Poisson model detected a significant Pre-GenAI trend ($p = 0.0654$ and $p = 0.0804$, respectively). Both models showed a
significant downward level shift at the start of the GenAI period in January 2023 (ITS level change of $-1.42$~pp, Poisson RR of 0.7601) and a significant downward shift in the monthly trend relative to the Pre-GenAI period (ITS slope change of $-0.078$~pp/month, ratio of monthly rate ratios of 0.9831). 
It indicates that repositories offer newcomers fewer newly labeled entry points each month, even after accounting for changes in overall issue volume.

Although GFI availability declined, the characteristics of tasks labeled as GFIs remained largely stable across the two periods. Among the 62,101 GFIs across two periods, \emph{feature} accounts for 30.97\% $\rightarrow$ 30.54\%, \emph{bug} for 31.75\% $\rightarrow$ 32.65\%, \emph{documentation} for 13.35\% $\rightarrow$ 12.95\%, and \emph{unknown} for 12.42\% $\rightarrow$ 11.82\% ($\chi^2 = 38.01$, $df = 8$, $p < 0.001$, with every category shifting by less than 1\%). Across the 32,994 primary resolving PRs of resolved GFIs (430 repositories), median lines changed shifted slightly from 45 to 43, which is not statistically significant under repository fixed effects ($\ln(1+y)$ difference $-0.0767$, $p = 0.0778$, $R^2 = 0.1971$); files modified (median 3 in both periods, $p = 0.8203$, $R^2 = 0.1681$), commits (median 3 in both periods, $p = 0.8770$, $R^2 = 0.2037$), and revision rounds (median 0 in both periods; mean 0.77 $\rightarrow$ 0.75, $p = 0.6556$, $R^2 = 0.1822$) likewise showed no significant change.

\rqsummary{GFI availability declined, while the mix of task types and the measured implementation characteristics remained largely stable. The ratio of newly labeled GFIs to newly created issues fell from 4.75\% in the Pre-GenAI period to 3.31\% in the GenAI period, with an estimated downward trend from January 2023 onward. The mean number of newly labeled GFIs per valid repository--month also fell by 37.0\%, from 3.24 to 2.04.}

\subsubsection{Changes in Newcomer Participation and Task Competition}
\label{sec:rq1_participation_results}

Despite the declining supply of GFIs, PR participation per GFI increases in the GenAI period (Table~\ref{tab:rq1_participation}). The proportion of GFIs receiving at least one PR rises from 59.27\% to 63.88\%. Among GFIs receiving PRs, the proportion whose first PR is submitted by a newcomer increases from 29.72\% to 32.81\%, while the proportion receiving PRs from multiple authors more than doubles, from 6.80\% to 13.80\%. All three changes are statistically significant. These results indicate increased newcomer participation in GFI-related development, while the growing prevalence of multi-author submissions suggests intensified task competition.
\begin{table}[t]
  \centering
  \scriptsize
  \setlength{\tabcolsep}{3pt}
  \begin{threeparttable}
  \caption{
  PR Submission Patterns for GFIs}
  \label{tab:rq1_participation}
  \begin{tabularx}{0.98\linewidth}{>{\raggedright\arraybackslash}X rrr r rr}
    \toprule
    Metric & $n$ (Pre-GenAI / GenAI) & Pre-GenAI & GenAI & Clustered Logit OR [95\% CI] & Logit $p$ & Wilcoxon $p$ \\
    \midrule
    GFIs receiving PRs& 25,191 / 36,910 & 59.27\% & 63.88\% & 1.2154 [1.0078, 1.4659] & \textbf{0.0413} & \textbf{2.37e-08} \\
    GFIs with a newcomer as first PR author & 14,931 / 23,579 & 29.72\% & 32.81\% & 1.1549 [1.0383, 1.2845] & \textbf{0.0080} & \textbf{1.30e-05} \\
    GFIs receiving PRs from multiple authors & 14,931 / 23,579 & 6.80\% & 13.80\% & 2.1919 [1.9018, 2.5263] & \textbf{2.41e-27} & \textbf{1.93e-22} \\
    \bottomrule
  \end{tabularx}
  \begin{tablenotes}\footnotesize
    \item \emph{Note:} Within-repository paired Wilcoxon signed-rank tests are restricted to repositories with $\ge 10$ observations in each period, covering 437, 351, and 351 repositories, respectively.
  \end{tablenotes}
  \end{threeparttable}
\end{table}

However, increased participation is not accompanied by a clear improvement in GFI resolution (Table~\ref{tab:rq1_resolver}). 
The proportion of GFIs resolved by newcomers increases from 21.32\% to 23.44\%, and the newcomer share among resolved GFIs increases from 39.66\% to 42.64\%, although the statistical significance of these changes varies across analyses. 
Within a uniform 365-day observation window, the proportion of GFIs resolved through merged PRs does not increase significantly (49.59\% vs.\ 51.59\%), while the proportion closed without a merge decreases significantly from 31.84\% to 26.74\%.

\begin{table}[t]
  \centering
  \scriptsize
  \setlength{\tabcolsep}{3pt}
  \begin{threeparttable}
  \caption{GFI Resolution Outcomes}
  \label{tab:rq1_resolver}
  \begin{tabularx}{0.92\linewidth}{>{\raggedright\arraybackslash}X rrr r r}
    \toprule
    Metric & $n$ (Pre-GenAI / GenAI) & Pre-GenAI & GenAI & Clustered Logit OR [95\% CI] & Logit $p$ \\
    \midrule
    GFIs resolved by newcomers & 25,191 / 36,910 & 21.32\% & 23.44\% & 1.1297 [0.9888, 1.2907] & 0.0728 \\
    Newcomer share among resolved GFIs & 13,534 / 20,081 & 39.66\% & 42.64\% & 1.1307 [0.9914, 1.2896] & 0.0670 \\
    GFIs resolved through merges & 25,191 / 28,643 & 49.59\% & 51.59\% & 1.0830 [0.9306, 1.2604] & 0.3027 \\
    GFIs closed without merges & 25,191 / 28,643 & 31.84\% & 26.74\% & 0.7813 [0.6609, 0.9237] & \textbf{0.0039} \\
    \bottomrule
    \end{tabularx}
     \begin{tablenotes}\footnotesize
    \item \emph{Note:} The second metric considers only GFIs
    resolved by non-bot contributors. The last two metrics use
    a uniform 365-day observation window.
  \end{tablenotes}
  \end{threeparttable}
\end{table}

\begin{figure}[t]
  \centering
  \includegraphics[width=0.6
  \linewidth]{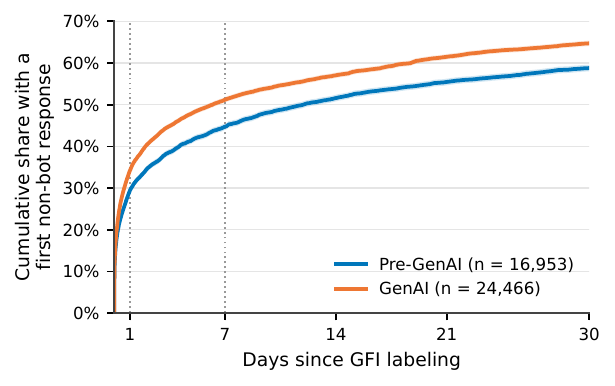}
  \caption{Kaplan--Meier cumulative incidence of the first non-bot response after GFI labeling across 41,419 GFIs with no comments or linked PRs prior to labeling. Shaded bands are 95\% confidence intervals; dotted lines mark days 1 and 7.}
  \label{fig:rq1_response}
  \Description{Kaplan--Meier curves over 0 to 30 days since GFI labeling comparing Pre-GenAI (blue, $n = 16{,}953$) and GenAI (orange, $n = 24{,}466$) periods with shaded 95\% confidence bands. The GenAI curve lies consistently above the Pre-GenAI curve, reaching approximately 34\% by day 1, 51\% by day 7, and 65\% by day 30, compared with 29\%, 45\%, and 59\% in the Pre-GenAI period.}
\end{figure}

Beyond changes in task participation and competition, we examine how quickly GFIs receive responses after labeling and who initiates these discussions. Figure~\ref{fig:rq1_response} shows the cumulative probability of GFIs receiving their first post-labeling response over time in the two periods.
The response rate within 7 days increases from 44.7\% to 51.2\%, and that within 30 days increases from 58.8\% to 64.7\%. Meanwhile, the median time to first response decreases from 11.92 to 6.21 days.
The Cox model shows that GFIs receive significantly faster responses in the GenAI period when accounting for repository differences (HR $= 1.25$, $p = 0.001$), although the difference is not significant in the unstratified model.
The composition of first responders also changes. The proportion of first responses from unaffiliated contributors increases from 23.72\% to 30.15\%, while that from project-affiliated contributors decreases from 21.40\% to 18.19\%, indicating greater involvement of external contributors in initiating GFI discussions.


\rqsummary{In the GenAI period, GFIs receive faster responses and attract greater newcomer participation, while competition for GFI tasks intensifies, as the proportion of GFIs attracting multiple PR authors nearly doubles. Although newcomers account for a larger share of GFI resolutions, the overall GFI resolution rate does not improve significantly.}

\subsubsection{Changes in Initial Contribution Success}
\label{sec:rq1_acceptance_results}

Beyond task availability and participation, we examine whether GFIs still help newcomers achieve successful initial contributions.
Table~\ref{tab:rq1_raw_accept} compares the acceptance rates of newcomers' first GFI and Non-GFI PRs. In the Pre-GenAI period, GFI PRs have a higher acceptance rate than Non-GFI PRs (75.47\% vs.\ 71.12\%), with an advantage of 4.35~pp. In the GenAI period, acceptance rates decline for both groups, but the decline is greater for GFI PRs (15.49~pp vs.\ 9.90~pp). As a result, the difference shifts from $+4.35$~pp to $-1.24$~pp, indicating that the acceptance advantage of GFI PRs disappears in the GenAI period.
\begin{table}[t]
  \centering
  \footnotesize
  \begin{threeparttable}
  \caption{Acceptance Rates of Newcomers' First GFI and Non-GFI PRs}
  \label{tab:rq1_raw_accept}
  \begin{tabularx}{0.7\linewidth}{>{\raggedright\arraybackslash}X rrr}
    \toprule
    First-PR Type & Pre-GenAI ($n$) & GenAI ($n$) & Change \\
    \midrule
    GFI & 75.47\% (4,883) & 59.97\% (11,685) & $-$15.49 pp \\
    Non-GFI & 71.12\% (9,459) & 61.22\% (26,808) & $-$9.90 pp \\
    Difference (GFI $-$ Non-GFI) & \textbf{$+$4.35 pp} & \textbf{$-$1.24 pp} & \textbf{$-$5.59 pp} \\
    \bottomrule
  \end{tabularx}
  \begin{tablenotes}\footnotesize
    \item \emph{Note:} Differences and changes are computed from unrounded rates and may differ by 0.01~pp from differences of the rounded values shown.
  \end{tablenotes}
  \end{threeparttable}
\end{table}


Table~\ref{tab:rq1_reg_accept} presents the regression results. Across all three models, the interaction between GFI and GenAI indicates a significant decline in the acceptance advantage of GFI PRs. This finding is consistent across different model specifications, including those accounting for PR change size, repository popularity, and repository fixed effects. In particular, after accounting for repository fixed effects and PR change size (M3), the $\text{GFI} \times \text{GenAI}$ interaction remains significantly below unity ($\text{OR} = 0.7235$, 95\% CI: [0.6411, 0.8165], $p < 0.001$).

\begin{table}[t]
  \centering
  \scriptsize
  \setlength{\tabcolsep}{2.5pt}
  \begin{threeparttable}
  \caption{Progressive Logistic Regression Results for Newcomers' First-PR Acceptance (M1--M3)}
  \label{tab:rq1_reg_accept}
  \begin{tabularx}{0.9\linewidth}{>{\raggedright\arraybackslash}X r rrr r}
    \toprule
    Model & $n$ & Pre-GenAI GFI ($p$) & GenAI ($p$) & GFI $\times$ GenAI [95\% CI] & Int.\ $p$ \\
    \midrule
    M1: Unadjusted Logit & 52,835 & 1.2492 ($<0.0001$) & 0.6410 ($<0.0001$) & 0.7599 [0.6669, 0.8658] & \textbf{3.73e-05} \\
    M2: Adjusted Logit & 52,835 & 1.1470 (0.0250) & 0.7091 ($<0.0001$) & 0.7678 [0.6719, 0.8773] & \textbf{0.00010} \\
    M3: Repo FE Logit & 52,337 & 1.2465 (0.00023) & 0.6864 ($<0.0001$) & 0.7235 [0.6411, 0.8165] & \textbf{1.57e-07} \\
    \bottomrule
  \end{tabularx}
  \begin{tablenotes}\footnotesize
    \item \emph{Note:} Estimates are odds ratios (OR) with repository-clustered robust standard errors (M1 and M2 cover 435 repositories; M3 covers 422 repositories with outcome variation, excluding 13 repositories totaling 498 PRs with all-merged or all-rejected outcomes). Explanatory fit (McFadden's pseudo-$R^2$): M1 $= 0.0099$; M2 $= 0.0221$; M3 $= 0.0901$.
  \end{tablenotes}
  \end{threeparttable}
\end{table}


\rqsummary{GFIs lose their acceptance advantage in supporting newcomers' initial contributions in the GenAI period, with the acceptance rate difference between GFI and Non-GFI first PRs shifting from $+4.35$~pp to $-1.24$~pp. This decline in relative advantage remains significant after controlling for repository differences and PR change size (M3: $\text{OR} = 0.7235$, $p < 0.001$).}

\section{RQ2: Sustained Contributions}
\label{sec:rq2}

This section examines how the role of GFIs in supporting newcomers' sustained contributions changed between the Pre-GenAI and GenAI periods. All analyses in this section are quantitative.

\subsection{Methods}
\label{sec:rq2_method}

Helping newcomers resolve a single starter issue achieves only half of the GFI mechanism's goal if those contributors fail to continue or remain confined to entry-level tasks. To evaluate whether GFIs' long-term onboarding role shifted between the Pre-GenAI and GenAI periods, we examine RQ2 along three complementary perspectives:
\begin{enumerate}
  \item \textbf{Overall sustained contribution (Section~\ref{sec:rq2_survival_method}):} We compare the likelihood of making a subsequent merged contribution between GFI and Non-GFI newcomers within the same repositories, and examine whether this difference changes between the two periods.
  \item \textbf{Transition to regular tasks (Section~\ref{sec:rq2_survival_method}):} Because overall retention may mask cases where newcomers repeatedly work on starter issues without becoming involved in regular development, we specifically track subsequent code contributions linked to Non-GFI issues.
  \item \textbf{Factors associated with sustained contribution (Section~\ref{sec:rq2_exp_method}):} Among newcomers whose first contribution is through a GFI, we examine whether the characteristics of their initial task, coordination experience, and review process are associated with sustained contribution in the GenAI period, or whether AI adoption has weakened the relationships between these early experiences and subsequent participation.
\end{enumerate}



The analysis includes \textbf{40,071 newcomers} whose first effectively merged PR in either the Pre-GenAI or GenAI period is explicitly linked to an issue. We divide them into four groups based on the type of their first task and the period of their first effective merge: GFI / Pre (3,893; median repository stars at the time of merge: 4,342), Non-GFI / Pre (7,927; median: 6,410), GFI / GenAI (7,971; median: 8,246), and Non-GFI / GenAI (20,280; median: 11,839).

\subsubsection{Sustained Contribution and Regular-Task Transition Analysis}
\label{sec:rq2_survival_method}

Because newcomers entering near the observation cutoff (\texttt{2026-07-01}) may have fewer than 180 or 365 observable follow-up days, we apply the same dual analytical design---combining survival analysis and fixed complete-window regressions---to both outcomes:
\begin{itemize}
  \item \textbf{KM Estimation and 365-Day Truncated Cox Proportional Hazards Models:} Newcomers without an event and with $< 365$ days of follow-up are right-censored. We plot four-group KM cumulative incidence curves with period-specific log-rank tests, and fit three progressive Cox models using Efron's tie handling and repository-clustered robust standard errors, targeting the $\text{GFI} \times \text{GenAI}$ interaction hazard ratio (HR):
  \begin{itemize}
    \item \textbf{M1 (Unadjusted):}
    \begin{equation}
      h(t \mid X_i) = h_0(t)\exp\big(\beta_1 \text{GFI}_i + \beta_2 \text{GenAI}_i + \beta_3 (\text{GFI}_i \times \text{GenAI}_i)\big).
      \label{eq:rq2_m1}
    \end{equation}
    \item \textbf{M2 (Controlling for Project Popularity):} Adds $\ln(1 + \text{stars}_{r(i),m(i)})$ in the month of the first effective merge. We include this control because repository popularity may be associated with newcomers' subsequent contribution opportunities.
    \item \textbf{M3 (Repository-Stratified Cox Model):} Allows each repository its own baseline hazard $h_{0,r}(t)$:
    \begin{equation}
      h_r(t \mid X_i) = h_{0,r}(t)\exp\big(\beta_1 \text{GFI}_i + \beta_2 \text{GenAI}_i + \beta_3 (\text{GFI}_i \times \text{GenAI}_i) + \gamma \ln(1 + \text{stars}_{r(i),m(i)})\big).
      \label{eq:rq2_m3}
    \end{equation}
  \end{itemize}
  \item \textbf{Fixed Complete-Window Regressions:} Restricted to newcomers with full 180-day observability ($n = 34,529$, 433 repositories) and full 365-day observability ($n = 31,018$, 432 repositories) prior to cutoff, fitting repository-clustered logistic models (controlling for $\ln(1+\text{stars})$) and repository fixed-effects LPMs to cross-check survival estimates.
\end{itemize}


\subsubsection{Initial GFI Experience and Subsequent Contribution Analysis}
\label{sec:rq2_exp_method}

From the 11,864 GFI-group newcomers, we retain \textbf{11,798 newcomers} whose first merged PR can be reliably matched to its corresponding GFI metadata. Among them, 10,461 have complete 180-day follow-up across 422 repositories, and 9,499 have complete 365-day follow-up across 418 repositories. Drawing on prior OSS onboarding literature~\cite{tan2020first,horiguchi2021onboarding,tan2023mentoring}, we examine nine features of newcomers' first GFI experience, organized into four dimensions:
\begin{itemize}
  \item \textbf{Claiming and assignment:} 
  Whether the GFI was formally assigned before the first PR was created, capturing whether formal task assignment is associated with subsequent contribution.
  \item \textbf{Collaboration and review:} Whether a maintainer replied within 24 hours, whether the PR underwent at least one ``maintainer feedback $\rightarrow$ author push'' revision round, and whether review included \texttt{CHANGES\_REQUESTED}, capturing early maintainer responsiveness, feedback engagement, and review outcomes.
  \item \textbf{Competitive environment:} Whether another non-bot author had already opened a PR for the same GFI before the newcomer's submission, capturing the level of early competition for the task.
  \item \textbf{Task and code scale:} The initial PR change size ($\ln(1 + \text{change\_size})$) and task-type indicators (\emph{bug}, \emph{feature}, and \emph{documentation}), capturing the size and type of the initial contribution.
\end{itemize}

Our primary analysis uses the 180-day complete-window sample ($n=10,461$), with subsequent effective merge as the outcome. We jointly include all nine features, a period indicator $\text{GenAI}_i$, the nine feature--period interactions, and repository popularity. We fit a logistic regression with repository-clustered robust standard errors:
\begin{equation}
  \text{logit}\big(P(Y_i = 1)\big) = \beta_0 + \sum_{k=1}^{9} \beta_k Z_{ik} + \delta \text{GenAI}_i + \sum_{k=1}^{9} \theta_k (Z_{ik} \times \text{GenAI}_i) + \gamma \ln(1 + \text{stars}_i),
  \label{eq:rq2_joint}
\end{equation}
where $e^{\beta_k}$ and $e^{\beta_k+\theta_k}$ represent the odds ratios (ORs) associated with feature $Z_k$ in the Pre-GenAI and GenAI periods, respectively. We test the latter using the linear combination $\beta_k+\theta_k=0$, while $e^{\theta_k}$ captures the relative change in the OR between periods. We additionally fit a 365-day complete-window logistic model ($n=9,499$) and a 365-day truncated Cox model using the full matched sample ($n=11,798$) as robustness checks.

Before modeling, we compute the pairwise Spearman rank correlation matrix across all main predictors (threshold $|\rho| \ge 0.7$) and variance inflation factors (VIF, threshold $\text{VIF} \ge 5$), and report C-index, LRT, McFadden pseudo-$R^2$, AIC, AUC, Brier score, and $R^2$.

\subsection{Results}
\label{sec:rq2_results}

\subsubsection{Changes in Sustained Contributions}
\label{sec:rq2_ret_results}

\begin{figure}[t]
  \centering
  \includegraphics[width=0.8\linewidth]{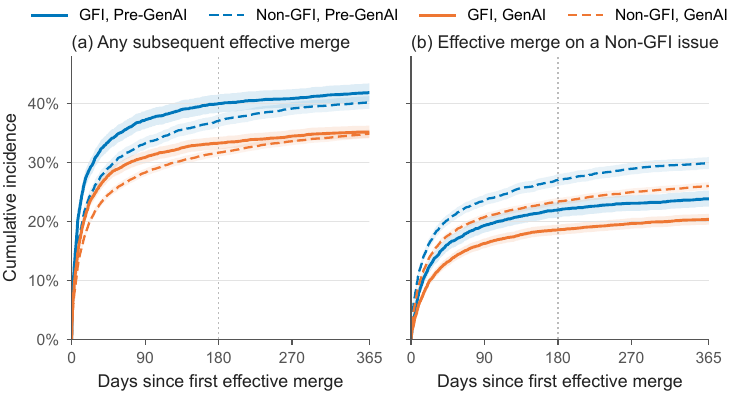}
  {\phantomsubcaption\label{fig:rq2_km_ret}}
  {\phantomsubcaption\label{fig:rq2_km_ng}}
  \caption{Kaplan--Meier cumulative incidence after the first effective merge, truncated at 365 days: (a) any subsequent effective merge; (b) an effective merge linked to a Non-GFI issue. Shaded bands are 95\% confidence intervals; the dotted line marks the 180-day window.}
  \label{fig:rq2_km}
  \Description{Two side-by-side Kaplan--Meier cumulative incidence panels sharing a y-axis from 0\% to 48\%, each covering 0 to 365 days after the first effective merge for four cohorts: GFI/Pre-GenAI (solid blue), Non-GFI/Pre-GenAI (dashed blue), GFI/GenAI (solid orange), and Non-GFI/GenAI (dashed orange). In panel (a), any subsequent effective merge, both GenAI curves lie below both Pre-GenAI curves across the full period, reaching about 35\% at day 365 compared with 40--42\% in the Pre-GenAI period. In panel (b), merges linked to a Non-GFI issue, Non-GFI/Pre-GenAI is highest at 29.9\%, followed by Non-GFI/GenAI at 26.0\%, GFI/Pre-GenAI at 23.8\%, and GFI/GenAI lowest at 20.3\%, with a persistent gap between Non-GFI and GFI cohorts in both periods.}
\end{figure}

Table~\ref{tab:rq2_km_ret} reports the 180-day and 365-day Kaplan--Meier (KM) cumulative incidences of subsequent effective merges across the four cohorts, while Figure~\ref{fig:rq2_km_ret} shows their cumulative incidence curves over the 365-day observation window.

The cumulative incidence of subsequent effective merges declines in the GenAI period for both GFI and Non-GFI newcomers. At 365 days, it decreases from 41.84\% to 35.17\% for GFI newcomers and from 40.19\% to 34.88\% for Non-GFI newcomers. Thus, neither group maintains its Pre-GenAI level of sustained contributions.

\begin{table}[t]
  \centering
  \footnotesize
  \caption{Kaplan--Meier Cumulative Incidence of Subsequent Effective Merges Across Four Newcomer Cohorts}
  \label{tab:rq2_km_ret}
  \begin{tabularx}{0.9\linewidth}{>{\raggedright\arraybackslash}X rrr}
    \toprule
    Cohort Group & $n$ & 180-Day Subsequent Merge [95\% CI] & 365-Day Subsequent Merge [95\% CI] \\
    \midrule
    GFI / Pre & 3,893 & 39.99\% [38.48\%, 41.55\%] & 41.84\% [40.31\%, 43.41\%] \\
    Non-GFI / Pre & 7,927 & 37.06\% [36.01\%, 38.14\%] & 40.19\% [39.12\%, 41.28\%] \\
    GFI / GenAI & 7,971 & 33.31\% [32.28\%, 34.38\%] & 35.17\% [34.11\%, 36.26\%] \\
    Non-GFI / GenAI & 20,280 & 31.67\% [31.02\%, 32.33\%] & 34.88\% [34.19\%, 35.56\%] \\
    \bottomrule
  \end{tabularx}
\end{table}

\begin{table}[t]
  \centering
  \scriptsize
  \setlength{\tabcolsep}{2.5pt}
  \begin{threeparttable}
  \caption{Cox and Fixed-Window Regression Results for Subsequent Effective Merges}
  \label{tab:rq2_models_ret}
  \begin{tabularx}{0.9\linewidth}{>{\raggedright\arraybackslash}X r r r r r}
    \toprule
    Model & $n$ & Pre GFI vs.\ Non-GFI [95\% CI] & $p$ & GFI $\times$ GenAI [95\% CI] & Int.\ $p$ \\
    \midrule
    Cox M1 unadjusted & 40,071 & HR $= 1.0881$ [0.9891, 1.1970] & 0.0827 & HR $= 0.9659$ [0.8779, 1.0627] & 0.4765 \\
    Cox M2 + stars & 40,071 & HR $= 1.0097$ [0.9179, 1.1108] & 0.8422 & HR $= 0.9680$ [0.8837, 1.0602] & 0.4830 \\
    Cox M3 repo-strat.\ + stars & 40,071 & HR $= 0.9945$ [0.9178, 1.0777] & 0.8932 & HR $= 0.9631$ [0.8841, 1.0490] & 0.3882 \\
    180d fixed-win.\ repo FE LPM & 34,529 & $+0.61$~pp [$-1.79$, $+3.00$] & 0.6186 & $-0.63$~pp [$-3.08$, $+1.82$] & 0.6155 \\
    365d fixed-win.\ repo FE LPM & 31,018 & $-0.44$~pp [$-2.93$, $+2.05$] & 0.7279 & $-0.10$~pp [$-2.66$, $+2.46$] & 0.9402 \\
    \bottomrule
  \end{tabularx}
  \begin{tablenotes}\footnotesize
    \item \emph{Note:} Cox models include 14,197 events; M3 contains 429 repository strata (with \texttt{GenAI} period main effect HR $= 0.9132$, $p = 0.0105$). Goodness-of-fit: M1 C-index $= 0.5286$, LRT $= 145.0$ ($p < 10^{-16}$), partial AIC $= 293,994.9$; M2 C-index $= 0.5669$, LRT $= 870.8$ ($p < 10^{-16}$), partial AIC $= 293,271.1$; M3 within-stratum C-index $= 0.5121$, LRT $= 173.7$ ($p < 10^{-16}$), partial AIC $= 133,305.0$. Fixed-window 180/365-day FE LPM $R^2 = 0.0896 / 0.0886$ (adjusted $R^2 = 0.0779 / 0.0757$); corresponding clustered Logit (+ stars) interaction OR $= 0.9955 / 1.0043$ ($p = 0.9394 / 0.9422$), AUC $= 0.5850 / 0.5833$, Brier $= 0.2185 / 0.2273$.
  \end{tablenotes}
  \end{threeparttable}
\end{table}


More importantly, as shown in Table~\ref{tab:rq2_models_ret}, GFI newcomers show no significant advantage in subsequent contributions over Non-GFI newcomers after accounting for repository characteristics. Although the unadjusted model shows a slightly higher subsequent-merge hazard for GFI newcomers in the Pre-GenAI period (M1: HR $= 1.0881$, $p = 0.0827$), this difference attenuates after controlling for repository popularity (M2: HR $= 1.0097$, $p = 0.8422$) and repository differences (M3: HR $= 0.9945$, $p = 0.8932$). GFI newcomers tend to come from less popular repositories than Non-GFI newcomers (median stars in Pre-GenAI: 4,342 vs.\ 6,410; GenAI: 8,246 vs.\ 11,839). After controlling for repository popularity, the estimated difference between the two groups becomes negligible and statistically non-significant.
The results also show that the GFI $\times$ GenAI interaction is non-significant across all five survival and fixed-window specifications (all $p > 0.38$), suggesting no significant change in the relative difference between GFI and Non-GFI newcomers between periods. 

\rqsummary{Sustained contributions declined for both GFI and Non-GFI newcomers in the GenAI period. After accounting for repository popularity and repository differences, GFI newcomers show no significant advantage in subsequent contributions. This relative difference also remains stable across the two periods, providing no evidence that GFI newcomers experience a greater relative decline than Non-GFI newcomers.}

\subsubsection{Changes in Transition to Regular Tasks}
\label{sec:rq2_ng_results}

Table~\ref{tab:rq2_km_ng} and Figure~\ref{fig:rq2_km_ng} report the KM cumulative incidences of subsequent effective merges linked to Non-GFI issues, representing newcomers' transition to regular development tasks. Table~\ref{tab:rq2_models_ng} presents the corresponding Cox and fixed-window regression results.

\begin{table}[t]
  \centering
  \footnotesize
  \caption{Kaplan--Meier Cumulative Incidence of Transition to Regular Tasks Across the Four Cohorts}
  \label{tab:rq2_km_ng}
  \begin{tabularx}{0.7\linewidth}{>{\raggedright\arraybackslash}X rr}
    \toprule
    Cohort Group & 180-Day Transition [95\% CI] & 365-Day Transition [95\% CI] \\
    \midrule
    GFI / Pre & 21.94\% [20.67\%, 23.27\%] & 23.84\% [22.53\%, 25.21\%] \\
    Non-GFI / Pre & 26.98\% [26.02\%, 27.98\%] & 29.91\% [28.92\%, 30.93\%] \\
    GFI / GenAI & 18.57\% [17.72\%, 19.46\%] & 20.34\% [19.44\%, 21.27\%] \\
    Non-GFI / GenAI & 23.38\% [22.79\%, 23.98\%] & 26.01\% [25.39\%, 26.65\%] \\
    \bottomrule
  \end{tabularx}
\end{table}

\begin{table}[t]
  \centering
  \scriptsize
  \setlength{\tabcolsep}{2.5pt}
  \begin{threeparttable}
  \caption{Cox Survival and Fixed-Window Regression Results for Transition to Regular Tasks}
  \label{tab:rq2_models_ng}
  \begin{tabularx}{0.9\linewidth}{>{\raggedright\arraybackslash}X r r r r r}
    \toprule
    Model & $n$ & Pre GFI vs.\ Non-GFI [95\% CI] & $p$ & GFI $\times$ GenAI [95\% CI] & Int.\ $p$ \\
    \midrule
    Cox M1 unadjusted & 40,071 & HR $= 0.7628$ [0.6815, 0.8539] & 2.56e-06 & HR $= 0.9841$ [0.8800, 1.1007] & 0.7794 \\
    Cox M2 + stars & 40,071 & HR $= 0.6978$ [0.6248, 0.7792] & 1.67e-10 & HR $= 0.9914$ [0.8879, 1.1070] & 0.8781 \\
    Cox M3 repo-strat.\ + stars & 40,071 & HR $= 0.7074$ [0.6380, 0.7844] & 5.10e-11 & HR $= 0.9861$ [0.8814, 1.1033] & 0.8075 \\
    180d fixed-win.\ repo FE LPM & 34,529 & $-6.06$~pp [$-8.33$, $-3.79$] & 1.71e-07 & $+0.81$~pp [$-1.45$, $+3.08$] & 0.4815 \\
    365d fixed-win.\ repo FE LPM & 31,018 & $-6.78$~pp [$-9.16$, $-4.41$] & 2.15e-08 & $+1.14$~pp [$-1.30$, $+3.59$] & 0.3588 \\
    \bottomrule
  \end{tabularx}
  \begin{tablenotes}\footnotesize
    \item \emph{Note:} Cox models include 9,794 events; M3 contains 421 repository strata (with \texttt{GenAI} period main effect HR $= 0.8845$, $p = 0.0021$). Goodness-of-fit: M1 C-index $= 0.5390$, LRT $= 206.4$; M2 C-index $= 0.5743$, LRT $= 797.6$; M3 within-stratum C-index $= 0.5187$, LRT $= 270.1$. Fixed-window 180/365-day FE LPM $R^2 = 0.0927 / 0.0966$; corresponding clustered Logit (+ stars) Pre GFI OR $= 0.6883 / 0.6640$ ($p = 3.90\times 10^{-8} / 5.55\times 10^{-10}$), interaction OR $= 1.0330 / 1.0502$ ($p = 0.6334 / 0.4751$).
  \end{tablenotes}
  \end{threeparttable}
\end{table}

The cumulative incidence of transition to regular tasks is consistently lower for GFI newcomers than for Non-GFI newcomers in both periods. Within 365 days, 23.84\% of GFI newcomers achieve a subsequent effective merge linked to a Non-GFI issue in the Pre-GenAI period, compared with 29.91\% of Non-GFI newcomers. The corresponding figures in the GenAI period are 20.34\% and 26.01\%, respectively.

This difference remains statistically significant after accounting for repository popularity and repository differences. In the Cox models, GFI newcomers have a significantly lower transition hazard than Non-GFI newcomers in the Pre-GenAI period (M3: HR $= 0.7074$, $p = 5.10\times 10^{-11}$). The fixed-window repository fixed-effects linear probability models (FE LPMs) show consistent differences at both 180 and 365 days, with estimated risk differences of $-6.06$~pp and $-6.78$~pp, respectively. Thus, even after accounting for repository differences, GFI newcomers are significantly less likely to make subsequent contributions through regular development tasks.

Meanwhile, the GFI $\times$ GenAI interaction is non-significant across all five specifications. For example, the interaction in Cox M3 is HR $= 0.9861$ ($p = 0.8075$), while the 180- and 365-day FE LPMs estimate differences of $+0.81$~pp and $+1.14$~pp ($p = 0.4815$ and $0.3588$), respectively. These results indicate no significant change in the relative transition difference between GFI and Non-GFI newcomers across the two periods.

Taken together with the results in Section~\ref{sec:rq2_ret_results}, these findings reveal a distinction between continued contribution and transition to regular development tasks. Although GFI newcomers show no significant disadvantage in the overall likelihood of making subsequent contributions after accounting for repository differences, they are significantly less likely to make those contributions through regular development tasks. For example, in the Pre-GenAI period, 41.84\% of GFI newcomers achieve a subsequent effective merge within 365 days, whereas only 23.84\% achieve one linked to a Non-GFI issue.

\rqsummary{GFI newcomers transitioned to regular (Non-GFI) tasks at significantly lower rates than Non-GFI newcomers in both periods. This difference remains after accounting for repository popularity and repository differences, and does not change significantly between periods. Thus, although the two groups show no significant difference in overall subsequent contributions after accounting for repository differences, GFI newcomers are consistently less likely to progress to regular development tasks.}

\subsubsection{Initial GFI Experience and Subsequent Contributions}
\label{sec:rq2_exp_results}
Across the 11,798 GFI newcomers with complete feature data, the correlations among predictors are relatively low (maximum $|\rho| = 0.4361$), and all VIFs range from 1.025 to 1.733. These results indicate no substantial multicollinearity among the predictors. Descriptively, competing PRs become more common in the GenAI period, increasing from 7.22\% to 14.18\%, while the distributions of other features remain relatively stable.

Table~\ref{tab:rq2_exp} presents the joint logistic regression results for subsequent effective merges within 180 days. We observe three notable associations.
First, \textbf{early task assignment is positively associated with subsequent contributions in both periods}. Newcomers whose first GFI issue is assigned to them before they create a PR are more likely to make subsequent contributions (Pre-GenAI: OR $= 1.3827$; GenAI: OR $= 1.3183$). This association does not differ significantly between periods (interaction $p = 0.6648$).
Second, \textbf{the size of the first PR is also positively associated with subsequent contributions in both periods}. Newcomers who make larger changes in their first PR tend to be more likely to contribute again. Specifically, a one-unit increase in log-transformed change size corresponds to 10.8\% higher odds of a subsequent effective merge in the Pre-GenAI period and 6.8\% higher odds in the GenAI period. The association does not change significantly between periods (interaction $p = 0.1804$).
Third, \textbf{the association between PR revisions and subsequent contributions differs between the two periods}. In the Pre-GenAI period, newcomers whose first PR undergoes at least one revision round are less likely to make subsequent contributions (OR $= 0.7759$, $p = 0.0034$). This negative association is not significant in the GenAI period (OR $= 0.9612$, $p = 0.5781$). Although the interaction is significant in the 180-day model ($p = 0.0420$), it is not significant in the 365-day logistic and Cox models, suggesting that this change is not robust across model specifications.

Beyond these findings, \textbf{documentation-related GFIs are negatively associated with subsequent contributions in both periods}. \textbf{Receiving a change request on the first PR is also negatively associated with subsequent contributions in the GenAI period}, while maintainer response time and prior competing PRs show no significant associations.

\begin{table}[t]
  \centering
  \scriptsize
  \setlength{\tabcolsep}{2.5pt}
  \begin{threeparttable}
  \caption{Joint Logistic Regression of First GFI Experience Features on 180-Day Subsequent Effective Merge ($n = 10,461$)}
  \label{tab:rq2_exp}
  \begin{tabularx}{0.9\linewidth}{>{\raggedright\arraybackslash}X lll r}
    \toprule
    First GFI Experience Feature & Pre OR ($p$) & GenAI OR ($p$) & Feature $\times$ GenAI OR [95\% CI] & Int.\ $p$ \\
    \midrule
    Assigned before PR & \textbf{1.3827} (0.00045) & \textbf{1.3183} (0.00014) & 0.9534 [0.7681, 1.1832] & 0.6648 \\
    Change size $\ln(1+\text{change\_size})$ & \textbf{1.1079} (1.00e-05) & \textbf{1.0678} (0.0012) & 0.9638 [0.9131, 1.0172] & 0.1804 \\
    Revision round & \textbf{0.7759} (0.0034) & 0.9612 (0.5781) & \textbf{1.2388 [1.0078, 1.5227]} & \textbf{0.0420} \\
    Task: documentation & \textbf{0.5812} (1.84e-06) & \textbf{0.7709} (0.0262) & 1.3264 [0.9394, 1.8729] & 0.1086 \\
    Task: feature & 0.9830 (0.8789) & 1.0191 (0.8350) & 1.0367 [0.8037, 1.3373] & 0.7813 \\
    Task: bug & 0.8834 (0.2434) & 1.0698 (0.4474) & 1.2110 [0.9440, 1.5534] & 0.1319 \\
    Maintainer reply $\le$24h & 1.0897 (0.2723) & 1.0703 (0.2982) & 0.9822 [0.8110, 1.1896] & 0.8544 \\
    Requested changes & 0.9708 (0.7605) & \textbf{0.8450} (0.0257) & 0.8705 [0.6929, 1.0937] & 0.2336 \\
    Prior competing PR & 0.9160 (0.5322) & 0.9353 (0.4639) & 1.0212 [0.7322, 1.4241] & 0.9018 \\
    \bottomrule
  \end{tabularx}
  \begin{tablenotes}\footnotesize
    \item \emph{Note:} The model covers 422 repositories, controls for \texttt{GenAI} and repository popularity, and uses repository-clustered robust standard errors. The reference category for task type is ``other/unknown.'' Goodness-of-fit: log-likelihood $= -6,653.1$, LRT $\chi^2 = 334.6$ ($df = 20, p < 10^{-16}$), McFadden pseudo-$R^2 = 0.0245$, AIC $= 13,348.1$, ROC-AUC $= 0.6009$, Brier $= 0.2224$, H--L $\chi^2 = 6.65$ ($df = 8, p = 0.574$). 
  \end{tablenotes}
  \end{threeparttable}
\end{table}

\rqsummary{Among newcomers who successfully resolved GFIs, receiving an issue assignment before submitting the first PR and making larger changes in the first PR were positively associated with subsequent contributions in both periods. Documentation-related tasks were negatively associated with subsequent contributions in both periods. PR review and revision experiences also showed negative associations, with revision rounds significant only in the Pre-GenAI period and change requests significant only in the GenAI period.}

\section{RQ3: AI-Related Challenges and Community Governance}
\label{sec:rq3}

Sections~\ref{sec:rq1} and \ref{sec:rq2} quantify changes in GFI participation and contribution outcomes across the Pre-GenAI and GenAI periods. To understand the underlying mechanisms, we examine AI-related discussions and linked PRs in GenAI-period GFIs across the 437 repositories, focusing on challenges throughout the GFI lifecycle and community governance responses, including their implications for newcomer participation.

\subsection{Methods}
\label{sec:rq3_method}

\subsubsection{Two-Stage Targeted Retrieval and Dataset Construction}
\label{sec:rq3_lexicon}

Manually examining all 36,910 GenAI-period GFIs is infeasible. We therefore conducted an exploratory investigation on 84 randomly sampled repositories (16 GenAI-period GFIs each; 1,344 GFIs and 5,492 comments), which identified 21 GFIs (1.6\%) with observable AI involvement across 11 repositories. While these cases revealed preliminary signals such as coding-agent contributions and automated bot activity, random sampling was too sparse to characterize challenges across the GFI lifecycle or examine community governance responses systematically. We therefore expanded the analysis to the full corpus of 36,910 GenAI-period GFIs across all 437 repositories, collecting full issue bodies, 158,004 pre-cutoff discussion comments, and 33,188 linked PRs via the GitHub GraphQL API. To identify AI-related threads at scale, we constructed the RQ3 dataset through a two-stage targeted retrieval pipeline in which lexical patterns and account lists were used strictly to retrieve candidate artifacts for human inspection.

\paragraph{Stage 1: Lexicon Construction and Refinement.}
We built a domain-specific retrieval lexicon from GenAI-period GFI texts in three steps. First, we assembled an initial high-recall seed filter by combining standard GenAI terms and major model/tool names from prior studies~\cite{xiao2026selfadmitted,li2025aiteammates} (e.g., \emph{AI}, \emph{LLM}, \emph{ChatGPT}, \emph{Copilot}, \emph{Claude}, \emph{Gemini}) with AI-related cues and \texttt{Bot} accounts observed during our 84-repository exploratory review. Because applying such a broad filter directly to all 158,004 discussion comments would produce excessive generic software-engineering noise for manual inspection, we first ran it on two tractable text sources: the GenAI-period threads from the 84-repository exploratory sample (issue bodies, comments, and bot messages) and all GenAI-period issue bodies across the 437 repositories (far fewer than the 158,004 discussion comments), manually verifying genuine AI-related seed issues. Second, we compared n-gram occurrences in these verified seed issues against the remaining GenAI-period issues using 1--3-gram log-odds ratios. Counting each n-gram at most once per issue prevented repetitive threads from dominating the rankings and yielded high-precision phrases (e.g., \emph{ai policy}, \emph{generated by ai}, \emph{if you are an llm}, \emph{claude code}, \emph{ai-generated}) for an initial lexicon. Third, we applied this initial lexicon to all GenAI-period issue bodies and all 158,004 comments to refine both precision and recall. For precision, we inspected matched records and pruned systematic false-positive triggers (such as tightening word boundaries so \emph{ai} would not match \texttt{airflow} or ``as an aide''). For recall, we applied a broad fallback filter (e.g., \emph{AI}, \emph{LLM}, \emph{generated}, \emph{prompt}, \emph{agent}, \emph{bot}, and bare tool names) only to human-authored comments missed by the initial lexicon, keeping manual inspection tractable while capturing missed colloquial reviewer judgments (e.g., \emph{smells of AI}, \emph{copy-pasted AI output}, \emph{we can't mentor Claude}) and bare comment-level tool mentions. In parallel, combining known coding-agent accounts from prior work~\cite{li2025aiteammates} with automated accounts observed among issue creators, commenters, and linked PR authors, we curated more than 30 verified AI bot and coding-agent accounts so that AI-authored artifacts without explicit keywords in their text would also be retrieved. The finalized specification comprised eight lexical pattern groups (K1--K8) and this verified account list (Table~\ref{tab:rq3_lexicon}).

\paragraph{Stage 2: Full-Corpus Retrieval and Manual Relevance Screening.}
Before matching, we stripped fenced code blocks, inline code, and URLs to reduce noise from code identifiers and links, while retaining HTML comments that could contain prompts targeting automated agents. Applying the finalized lexicon and verified account list to all 36,910 GenAI-period issue bodies, 158,004 comments, and 33,188 linked PRs yielded 2,790 candidate artifact records across 1,789 unique GFIs (948 issue titles/bodies, 1,662 comments, and 180 linked PRs; a single GFI could contribute multiple records). We then manually screened these candidates to verify genuine GenAI involvement in GFI onboarding, excluding unrelated matches such as issues implementing a project's own AI features, general machine-learning discussions, and lexical false positives (e.g., ``cursor'' referring to a mouse cursor). For verified bot and agent accounts and recurring standardized templates, we inspected representative threads to establish relevance criteria and applied them consistently; for all other human-authored records and ambiguous cases, we examined the full thread context. Manual screening removed 291 false-positive records (123 issue bodies and 168 comments) across 188 GFIs, fully excluding 166 GFIs. The resulting RQ3 dataset contains 2,499 relevant artifact records across 1,623 confirmed AI-related GFIs in 171 repositories, representing 4.40\% of the 36,910 GenAI-period GFIs.

\begin{table}[t]
  \centering
  \scriptsize
  \setlength{\tabcolsep}{3.5pt}
  \caption{Targeted-Retrieval Lexicon Categories and Verified AI Account Signals (Used Strictly for Candidate Retrieval)}
  \label{tab:rq3_lexicon}
  \begin{tabularx}{\linewidth}{>{\raggedright\arraybackslash}p{2.3cm} >{\raggedright\arraybackslash}X}
    \toprule
    Retrieval Group & Representative Patterns / Signals \\
    \midrule
    \texttt{K1} Tools \& models & \texttt{ChatGPT}, \texttt{GPT-4/5}, \texttt{Claude Code/Sonnet/Opus}, \texttt{GitHub Copilot}, \texttt{@copilot}, \texttt{Cursor}, \texttt{Gemini}, \texttt{Codex}, \texttt{Devin}, \texttt{Windsurf}; comment-level bare mentions (\texttt{@claude}, \texttt{@codex}, \texttt{@coderabbitai}, \texttt{@dosu}) \\
    \texttt{K2} AI bots \& platforms & \texttt{Dosu}, \texttt{RunLLM}, \texttt{CodeRabbit}, \texttt{Sweep}, \texttt{DeepWiki}, \texttt{JabRef Guru}, \texttt{Greptile}, \texttt{Kapa.ai} \\
    \texttt{K3} GenAI generic terms & \texttt{LLM}, \texttt{AIGC}, \texttt{generative AI}, \texttt{AI-generated/assisted/suggested}, \texttt{AI slop}, \texttt{vibe coding}, \texttt{agentic}, \texttt{coding agent} \\
    \texttt{K4} Self-reported usage & \texttt{generated/drafted/written with AI}, \texttt{I used/asked [tool]}, \texttt{with the help of [tool]} \\
    \texttt{K5} Rules \& governance & \texttt{AI usage policy}, \texttt{AI acknowledgment}, \texttt{not generated by AI}, \texttt{not eligible for unsupervised AI}, \texttt{if you are an LLM}, \texttt{human-in-the-loop} \\
    \texttt{K6} Agent scripts & \texttt{I am an AI}, \texttt{Autonomous Solution}, \texttt{Sovereign AI}, \texttt{production-ready fix}, \texttt{agentic workflow} \\
    \texttt{K7} AI task invitations & \texttt{great AI agent task}, \texttt{feed it into an LLM}, \texttt{try asking ChatGPT}, \texttt{letting Copilot} \\
    \texttt{K8} Reviewer judgment & \texttt{reeks/smells/looks like AI}, \texttt{copy-pasted AI output}, \texttt{throwing AI at}, \texttt{we can't mentor Claude}, \texttt{assign to @copilot} \\
    AI accounts & 30+ verified bot/agent logins matching issue creators, commenters, or PR authors (e.g., \texttt{copilot-swe-agent}, \texttt{coderabbitai}, \texttt{dosubot}, \texttt{runllm}, \texttt{devin-ai-integration}, \texttt{Kai-Rowan-the-AI}) \\
    \bottomrule
  \end{tabularx}
\end{table}

\subsubsection{Reflexive Thematic Analysis}
\label{sec:rq3_coding}

We conducted a reflexive thematic analysis~\cite{seaman1999qualitative,braun2006thematic} of the 1,623 confirmed AI-related GFIs, examining their discussions and linked PR outcomes. The GFI thread, including its issue body, comments, and associated PR context, served as the unit of analysis. The first two authors collaboratively examined the cases and iteratively developed and refined themes through discussion and revisiting the underlying evidence.

The analysis focused on two dimensions: negative mechanism challenges and community governance strategies. We identified six mutually exclusive categories of challenges involving negative effects of AI on GFI workflows, and three strategies that communities used to preserve the effectiveness of GFIs as an onboarding mechanism. We distinguished these strategies from defensive measures, such as imposing tenure requirements or withdrawing GFIs, that may restrict newcomer participation. We also recorded routine AI-related interactions without observable workflow friction or governance intervention. A GFI could exhibit both a challenge and a governance response.

The replication package provides a complete accounting of all 1,623 AI-related GFIs. In total, 611 GFIs exhibited at least one challenge and 207 involved at least one governance strategy, with 42 appearing in both categories. Another 108 involved only defensive measures. The remaining 739 showed no observable mechanism friction or governance intervention.

\subsection{Results}
\label{sec:rq3_results}

\subsubsection{Prevalence, Concentration, and Temporal Shift}
\label{sec:rq3_prevalence}

Observable AI signals appeared in \textbf{4.40\% (1,623/36,910)} of GenAI-period GFIs across \textbf{171 of 437} repositories. This activity was highly concentrated: two repositories from \texttt{PalisadoesFoundation} (\texttt{talawa-api} and \texttt{talawa}, collectively referred to as \emph{Palisadoes}) accounted for 716 of the 1,623 GFIs, primarily through issues created by the CodeRabbit bot and templated assignment rules. Excluding these two repositories, we identified \textbf{907 GFIs across 169 repositories}.
The number of GFIs with observable AI signals increased substantially over time. By year of first AI signal, the counts were 27 in 2023, 113 in 2024, 640 in 2025, and 842 in the first half of 2026 (excluding Palisadoes: 27, 89, 475, and 315, respectively).\footnote{These yearly counts sum to 1,622 (906 excluding Palisadoes). The remaining GFI (\texttt{microsoft/terminal\#11767}) was labeled as a GFI in 2024, but its first AI signal dates to 2021.}
Negative mechanism challenges (P1--P6) also became more visible over time, increasing from 2 GFIs in 2023 and 10 in 2024 to 149 in 2025 and 450 in the first half of 2026. Excluding Palisadoes, the corresponding counts were 2, 10, 144, and 106, respectively.

\subsubsection{AI-Related Challenges Undermining the GFI Mechanism (P1--P6)}
\label{sec:rq3_barriers}

Across 611 GFIs exhibiting these challenges from 90 repositories, the identified challenges span all stages of the GFI lifecycle (Table~\ref{tab:rq3_problems}). Only 10 GFIs are classified into multiple challenge categories.

\begin{table}[t]
  \centering
  \scriptsize
  \setlength{\tabcolsep}{3pt}
  \begin{threeparttable}
  \caption{Six Mechanism-Level AI Challenges Across 36,910 GenAI-Period GFIs}
  \label{tab:rq3_problems}
  \begin{tabularx}{\linewidth}{l >{\raggedright\arraybackslash}p{1.65cm} >{\raggedright\arraybackslash}X r r r >{\raggedright\arraybackslash}p{2.35cm}}
    \toprule
    ID & GFI Stage & Negative Mechanism Challenge & GFIs & Repos & Ex-Pal (GFI/Repo) &  Annual Count\\
    \midrule
    \textbf{P1} & Creation \& curation & Low-quality AI-generated tasks & 356 & 11 & 11 / 9 & 2025: 11; 2026: 345 \\
    \textbf{P2} & Claiming \& discussion & Claiming noise and disorder & 51 & 19 & 49 / 18 & 2024: 1; 2025: 19; 2026: 31 \\
    \textbf{P3} & Implementation & Coding agents crowding out newcomer opportunities & 155 & 50 & 155 / 50 & 2023: 2; 2024: 2; 2025: 107; 2026: 44 \\
    \textbf{P4} & PRs \& review & Increased review burden from unverified AI submissions & 39 & 29 & 37 / 28 & 2024: 3; 2025: 8; 2026: 28 \\
    \textbf{P5} & Verification & Challenges in identifying and verifying AI contributions & 10 & 7 & 10 / 7 & 2024: 3; 2025: 2; 2026: 5 \\
    \textbf{P6} & Onboarding goal & Erosion of GFIs' learning value & 14 & 10 & 14 / 10 & 2024: 1; 2025: 6; 2026: 7 \\
    \midrule
    \multicolumn{3}{l}{\textbf{Total (deduplicated across P1--P6)}} & \textbf{611} & \textbf{90} & \textbf{262 / 88} & 2023: 2; 2024: 10; 2025: 149; 2026: 450 \\
    \bottomrule
    \end{tabularx}
    \begin{tablenotes}\footnotesize
    \item \textit{Note:} ex-Pal denotes counts excluding two repositories from Palisadoes (\texttt{talawa-api} and \texttt{talawa}). Annual counts assign each GFI to the year of its earliest record supporting the challenge; 2026 covers January--June only.
    \end{tablenotes}
   \end{threeparttable}  
\end{table}

\paragraph{\problemicon\ \textbf{P1: Low-quality AI-generated tasks} (356 GFIs, 11 repos).}
P1 captures cases where AI-generated or AI-assisted task creation undermines task quality or claiming workflows. First, automated bot creation produced large volumes of non-viable or difficult-to-claim tasks (347 GFIs). In Palisadoes, 339 of 515 \texttt{coderabbitai}-created GFIs (65.8\%) were closed as \texttt{NOT\_PLANNED}, and 98.8\% received no linked PR, compared with 24.4\% and 74.8\%, respectively, among other GFIs in the same repositories ($n=767$). Bot-created tasks also faced claiming barriers, with \texttt{palisadoes-bot} rejecting contributors' \texttt{/assign} requests on five GFIs (e.g., \texttt{talawa-api\#4250}). Other examples include duplicate issues (\texttt{talawa-api\#5192}), bots unable to answer follow-up questions (\texttt{onnx\#7226}), and tasks pre-assigned to \texttt{@copilot} (\texttt{storybook\#34258}). Second, nine human-posted GFIs contained AI-drafting errors, including hallucinated APIs, non-existent classes, and irrelevant file references. Contributors explicitly acknowledged such errors in \texttt{sktime\#7386} (\emph{``these are probably AI hallucinations from when I made the list quickly''}) and \texttt{pytorch\#162812} (\emph{``this API was hallucinated by ChatGPT''}); similar cases appeared in \texttt{airflow\#53846} and \texttt{openlibrary\#11008}.

\paragraph{\problemicon\ \textbf{P2: Claiming noise and disorder} (51 GFIs, 19 repos).}
AI tools and external agent accounts increasingly targeted the \texttt{good first issue} label, disrupting task coordination through unsolicited and repetitive interactions. External agent accounts repeatedly posted unsolicited proposals, claims, or execution logs on GFIs. For example, \texttt{harishn1408} posted 219 \emph{``Sovereign AI / Autonomous Solution''} comments across 16 GFIs (38 on \texttt{next.js\#53473} alone), \texttt{nk-ag} posted 25 execution logs on \texttt{vscode}, and \texttt{RepoBirdBot} explicitly targeted \texttt{pipedream\#17905} because \emph{``it's marked `good first issue', currently unassigned, has a clear description.''} Meanwhile, contributors pasted verbose, codebase-blind AI plans (\texttt{airflow\#59840}: \emph{``it adds additional effort to review plans like that''}; \texttt{quarkus\#45746}: \emph{``blind analysis done by some AI''}) or bypassed existing assignments via automated claiming (\texttt{talawa\#2868} noting ``copy cat accounts'' requesting nearly 100 issues; \texttt{sktime\#9368}: \emph{``barrage of requests for `take'\,''}; \texttt{JabRef\#16035}).

\paragraph{\problemicon\ \textbf{P3: Coding agents crowding out newcomer opportunities} (155 GFIs, 50 repos).}
Autonomous coding agents opened 180 linked PRs across 155 GFIs, 
concentrated in 2025 (107 GFIs) and heavily clustered in repositories such as \texttt{MudBlazor} (32 GFIs) and \texttt{react-native-windows} (18 GFIs). Resolution records 
show sharp crowding out: across these 155 GFIs, agents resolved 80 (51.6\%), 52 (33.5\%) remained unresolved, experienced humans resolved 15 (9.7\%), and newcomers resolved only 8 (5.2\%). The newcomer resolution rate was only about one-quarter of
the 21.2\% rate across the remaining 4,670 GenAI-period
GFIs in the same 50 repositories. Worse, among the 51 GFIs that also received human PRs, 22 had a human PR submitted before the first agent PR, yet 10 of those 22 ultimately merged the agent PR. For example, in \texttt{ignite\#3435}, maintainers closed two open newcomer PRs in favor of a later \texttt{@copilot} PR. In \texttt{uno\#16706}, an agent resolved the issue months after a newcomer had proposed a solution.

\paragraph{\problemicon\ \textbf{P4: Increased review burden from unverified AI submissions} (39 GFIs, 29 repos).}
GFIs with clearly defined tasks, particularly documentation issues, attracted large numbers of untested AI-generated PRs. Examples include \texttt{go-github\#3939}, \texttt{optuna\#4508}, and \texttt{excalidraw\#9541}. A maintainer described a PR in \texttt{vscode\#211083} as \emph{reeks of an AI change that wasn't tested''}. Although GenAI makes submitting PRs much easier, reviewing them still requires human effort. Some contributors admitted to skipping code review (\texttt{mumble\#7165}: \emph{100\% AI, I haven't review the code''}). Others applied AI review suggestions without sufficient verification, introducing regressions (\texttt{talawa-api\#4829}, where this broke standalone container startup), or were unable to maintain their own patches (\texttt{lighthouse\#3108}). Maintainers also described the frustration of \emph{convers[ing] with LLMs''} when \emph{there is no user on the other end''} (\texttt{Anki-Android\#20853}, \texttt{go-github\#3939}).

\paragraph{\problemicon\ \textbf{P5: Challenges in identifying and verifying AI contributions} (10 GFIs, 7 repos).}
Because reliable automated AI detectors do not exist (\texttt{go-github\#3939}), maintainers rely on stylistic heuristics (\emph{``smells/looks like AI''}), risking false accusations against non-AI writers (\texttt{pylint\#8392}: \emph{``I didn't use an LLM''}) and non-native English speakers who use LLMs purely for prose formatting (\texttt{Anki-Android\#19340}; \texttt{JabRef\#14897}). External agent use also introduces licensing and provenance compliance checks (\texttt{airflow\#43238}, invoking Apache generative tooling policy).

\paragraph{\problemicon\ \textbf{P6: Erosion of GFIs' learning value} (14 GFIs, 10 repos).}
Maintainers explicitly warn that offloading GFIs to AI defeats the label's core educational mission: \emph{``they are for humans to learn with. We could run the AI ourselves if that's all we cared about!''} (\texttt{gleam\#5368}), \emph{``We can't mentor Claude''} (\texttt{Anki-Android\#18553}), and \texttt{qutip\#2880} closing agent PRs to preserve tasks for human familiarization, while \texttt{scikit-learn\#30621} closed a beginner meta-issue noting projects must rethink how beginner-friendly tasks are framed.

\subsubsection{Governance Strategies Preserving GFI Effectiveness (S1--S3)}
\label{sec:rq3_responses}

We identify three governance strategies that address AI-related challenges while preserving genuine newcomers' opportunities to participate in GFIs. These strategies cover 207 GFIs and 49 repositories, as shown in Table~\ref{tab:rq3_strategies}.

\begin{table}[t]
  \centering
  \scriptsize
  \setlength{\tabcolsep}{3pt}
  \caption{Governance Strategies Preserving GFI Onboarding Effectiveness}
  \label{tab:rq3_strategies}
  \begin{tabularx}{0.9\linewidth}{l >{\raggedright\arraybackslash}X >{\raggedright\arraybackslash}p{1.45cm} r r r}
    \toprule
    Strategy & Concrete Practice & Target & GFIs & Repos & Ex-Pal (GFI/Repo) \\
    \midrule
    \multicolumn{3}{l}{\textbf{S1. Explicit AI Usage Norms}} & \textbf{176} & \textbf{32} & \textbf{66 / 30} \\
    \quad S1a & 
    Restrictions on unsupervised AI use & P4, P6 & 13 & 12 & 13 / 12 \\
    \quad S1b & Conditional AI use with human verification \& verification & P4 & 13 & 10 & 13 / 10 \\
    \quad S1c & 
    Documented AI policies and disclosure & P2, P4, P5 & 154 & 16 & 44 / 14 \\
    \midrule
    \multicolumn{3}{l}{\textbf{S2. Human-First Task Allocation}} & \textbf{32} & \textbf{21} & \textbf{31 / 20} \\
    \quad S2a & 
    Newcomer task protection & P3, P4 & 10 & 9 & 10 / 9 \\
    \quad S2b & 
    Prompt-based agent detection & P2, P5 & 9 & 4 & 9 / 4 \\
    \quad S2c & 
    Behavior-based enforcement & P1, P2, P4 & 13 & 9 & 12 / 8 \\
    \midrule
    \multicolumn{3}{l}{\textbf{S3. Contributor Self-Regulation and Co-Governance}} & \textbf{14} & \textbf{11} & \textbf{14 / 11} \\
    \quad S3a & 
    Self-regulation of AI use & P2, P4--P6 & 9 & 6 & 9 / 6 \\
    \quad S3b & 
    Contributor participation in AI governance & P2, P4 & 5 & 5 & 5 / 5 \\
    \midrule
    \multicolumn{3}{l}{\textbf{Total (deduplicated across S1--S3)}} & \textbf{207} & \textbf{49} & \textbf{96 / 47} \\
    \bottomrule
  \end{tabularx}
\end{table}

\paragraph{\strategyicon\ \textbf{S1: Explicit AI usage norms} (176 GFIs, 32 repos).}
Projects clarify their AI usage rules in GFI descriptions, issue templates, and contribution guidelines. Thirteen GFIs (12 repos) reserve GFI tasks for human learning by banning or discouraging unsupervised AI fixes (\textbf{S1a}), as in \texttt{numba\#10408}, which adopts LLVM's no-AI-for-GFI policy, and \texttt{terminal\#17650}. Another 13 GFIs (10 repos) allow AI assistance under certain conditions (\textbf{S1b}), requiring contributors to understand the code and provide evidence that their changes work. For example, \texttt{grafana/k6\#5174} requires reproducible test scripts showing both passing and failing cases, while \texttt{airflow\#66986} asks contributors to provide screenshots of locally built documentation. The remaining 154 GFIs (16 repos; ex-Pal 44 / 14) include AI policies or disclosure checkboxes in issue templates and contribution guidelines (\textbf{S1c}), as seen in \texttt{terraform-provider-aws}, \texttt{NewPipe}, and \texttt{Cesium}, as well as policy-creation issues such as \texttt{pipecd\#6813}.

\paragraph{\strategyicon\ \textbf{S2: Human-first task allocation} (32 GFIs, 21 repos).}
Rather than abandoning assignment or blocking all newcomers, projects protect active human contributors through three targeted mechanisms: (1) \textbf{S2a (10 GFIs, 9 repos)} assigns a GFI to a newcomer who actively follows up on the task, helping prevent low-quality PRs (\texttt{JabRef\#15560}, \texttt{lighthouse\#3108}). In 8 other GFIs, maintainers close competing or experimental coding-agent PRs to give newcomers a chance to complete the task, as in \texttt{cbioportal\#11924} and \texttt{react-native-windows\#14154}; (2) \textbf{S2b (9 GFIs, 4 repos)} adds prompts in hidden HTML comments to identify AI-generated submissions (\texttt{sktime\#9215}, \texttt{PlasmaPy\#3258}, \texttt{scikit-learn\#30621}). However, \texttt{go-github\#3939} notes that static ``magic strings'' become ineffective once their use is known; and (3) \textbf{S2c (13 GFIs, 9 repos)} removes confirmed AI spam or unreviewed submissions (\texttt{airflow\#59358}, \texttt{Prefect\#18617}, \texttt{qutip\#2880}) to reopen tasks for legitimate contributors.

\paragraph{\strategyicon\ \textbf{S3: Contributor self-regulation and co-governance} (14 GFIs, 11 repos).}
Contributors also help maintain trust in GFI processes through self-regulation and participation in community governance. Some disclose how they use AI or refrain from using it when a task is intended for human contributions (\textbf{S3a}: 9 GFIs), as in \texttt{polars\#26290}, where a contributor states: \emph{``I used AI to understand the problem, but implemented the code by hand''}, and \texttt{Cirq\#7941}. Others participate in community governance (\textbf{S3b}: 5 GFIs) by taking over AI PRs after they are closed (\texttt{lighthouse\#3108}), reporting accounts that disguise LLM-generated contributions as human work (\texttt{linguist\#7630}), or helping design AI disclosure labels (\texttt{go-github\#3939}).

\subsubsection{Governance Responses and Tensions}
\label{sec:rq3_tensions}

Problems and governance strategies co-occur in 42 GFIs. We observe four recurring problem--response patterns: maintainers close competing agent PRs to preserve opportunities for human newcomers (\textbf{P3 $\times$ S2a}: 8 GFIs); projects reinforce the human-learning purpose of GFIs when it is threatened by AI use (\textbf{P6 $\times$ S1a}: 6 GFIs); maintainers unassign contributors or close PRs following low-quality AI submissions (\textbf{P4 $\times$ S2c}: 7 GFIs); and contributors clarify how they used AI to address suspicions about AI-generated contributions (\textbf{P5 $\times$ S3a}: 5 GFIs).
However, some communities adopt defensive measures that may limit newcomers' opportunities to participate in GFIs. We identify three types of measures across 116 GFIs and 8 repositories:

\paragraph{\defenseicon\ \textbf{Newcomer exclusion through eligibility requirements} (50 GFIs, 4 repos).}
Palisadoes (43 GFIs) requires applicants to have 18 months of GitHub history and 12 months of active commits, excluding newcomers even when their PRs pass CI and receive CodeRabbit bot approval (\texttt{talawa\#2910}). Other projects require prior contributions (\texttt{tuist\#5552}) or use opaque checks for ``undirected AI usage'' (\texttt{jabref-machine}).

\paragraph{\defenseicon\ \textbf{GFI withdrawal or assignment removal} (7 GFIs, 5 repos).}
Some projects close GFI tasks and handle them internally (\texttt{optuna\#4508}, \texttt{optuna\#6029}), while others close beginner-oriented issues or remove issue assignment altogether (\texttt{scikit-learn\#30621}, \texttt{airflow\#64116}, \texttt{openlibrary\#12534}). These measures reduce opportunities for newcomers to claim tasks before contributing, a step associated with newcomer retention in Section~\ref{sec:rq2}.

\paragraph{\defenseicon\ \textbf{Mechanical AI-review gates} (64 GFIs, 3 repos).}
Palisadoes requires CodeRabbit approval for contributions. However, this requirement can encourage contributors to satisfy review checklists without addressing the underlying issues, as illustrated by a contributor resolving CodeRabbit suggestions without implementing them (\texttt{talawa-api\#3084}) and an unverified change that introduced a regression (\texttt{talawa-api\#4829}).

Beyond these defensive measures, we observe a \textbf{potential asymmetry in how communities treat AI use by maintainers and newcomers}. In 15 of the 52 repositories adopting governance strategies or defensive measures, maintainers also use AI to draft GFIs, provide hints, or support triage. Palisadoes illustrates this tension: maintainers used \texttt{coderabbitai} bot to create 515 GFIs while requiring human newcomers to have 18 months of GitHub history. Such practices raise questions about whether communities apply consistent expectations to AI use by maintainers and newcomers.

\rqsummary{We identify six challenges spanning the GFI lifecycle, including \textit{low-quality AI-generated tasks}, \textit{claiming noise and disorder}, \textit{competition from coding agents}, \textit{increased review burden}, \textit{difficulties in verifying AI contributions}, and \textit{erosion of learning value}. In response, communities adopt three types of governance strategies: \textit{explicit AI usage norms}, \textit{human-first task allocation}, and \textit{contributor self-regulation and co-governance}. However, some defensive responses, such as \textit{eligibility requirements} and \textit{GFI withdrawal}, may create additional barriers to newcomer participation. We also observe a potential asymmetry in AI governance: maintainers use AI to create tasks, provide hints, or support triage, while newcomers face restrictions on AI use and participation. Together, these findings highlight the challenges of governing AI use while preserving equitable newcomer participation in OSS communities.}

\section{Discussion}
\label{sec:discussion}

Taken together, our findings reveal a changing role of GFIs in newcomer onboarding in the GenAI era. Although newcomer participation in GFIs has increased, their availability has declined, competition has intensified, and their advantage in supporting initial PR acceptance has disappeared (Section~\ref{sec:rq1}). Beyond initial contributions, GFI newcomers remain less likely to progress to regular development tasks, despite showing no significant relative disadvantage in overall subsequent contributions (Section~\ref{sec:rq2}). Meanwhile, AI introduces new challenges to the GFI lifecycle and prompts communities to adopt various governance strategies (Section~\ref{sec:rq3}). We discuss these findings along the newcomer onboarding trajectory, from initial contributions to sustained participation, while considering the implications of AI-related community governance.

\subsection{Task Availability, Competition, and First-PR Acceptance}
\label{sec:disc_entry}

\textbf{At the issue level, fewer starter tasks were available, while competition for each task increased.} The average number of newly labeled GFIs per valid repository--month declined by 37.0\% between the Pre-GenAI and GenAI periods (3.24 to 2.04). Both aggregate time-series and repository fixed-effects count models show that GFI availability dropped in January 2023 and continued to decline afterward (Section~\ref{sec:rq1_supply_results}). 
Despite the decline in GFI supply, a larger share of GFIs received PRs, newcomers accounted for a larger share of first PR submissions, and the proportion of PR-receiving GFIs attracting multiple PR authors increased from 6.80\% to 13.80\% (Section~\ref{sec:rq1_participation_results}). Although newcomers accounted for over two-fifths of non-bot GFI resolutions, the overall 365-day merge resolution rate did not improve significantly. This is consistent with prior evidence that starter labels alone do not ensure task completion~\cite{tan2020first}. However, these issue-level results do not tell us whether newcomers who submitted first PRs were more likely to get them accepted.

To examine this, we compared first PRs from GFI newcomers with those from Non-GFI newcomers in the same repositories (Section~\ref{sec:rq1_acceptance_results}). 
Our comparison shows that acceptance rates declined in both groups during the GenAI period, but the decline was greater for GFI PRs. \textbf{The raw acceptance difference shifted from $+4.35$ to $-1.24$ percentage points, meaning that GFI PRs went from having an acceptance advantage to having a slight disadvantage relative to Non-GFI PRs.} 
One possible explanation is that AI coding assistance makes it easier to produce initial code contributions~\cite{song2026copilot}, potentially leading to more submissions competing for a smaller pool of GFIs. Since each issue typically has room for only one accepted solution, this may reduce individual contributors' chances of having their PRs merged. Qualitative analysis also indicates direct competition from autonomous coding agents (P3, Section~\ref{sec:rq3_barriers}). Among 155 GFIs entered by coding agents, 5.2\% were resolved by newcomers, compared with 21.2\% of other GFIs in the same 50 repositories during the GenAI period. Moreover, in 10 of the 22 cases where a human submitted a PR before the first agent PR, the agent PR was ultimately merged. \textbf{These observations illustrate how competition among human and automated contributors can complicate task claiming, contribution verification, and merge decisions.}

\subsection{Coordination and Verification in Newcomer Work}
\label{sec:disc_coordination}

Prior GFI research emphasized reducing technical barriers through self-contained tasks and clear descriptions~\cite{steinmacher2015slr,tan2020first}. \textbf{Our findings suggest that, as AI makes code generation easier, coordination becomes a more prominent concern}~\cite{song2026copilot}. GFIs received faster initial responses in the GenAI period, but unaffiliated external first responders increased from 23.72\% to 30.15\%, while project-affiliated responders decreased from 21.40\% to 18.19\% (Section~\ref{sec:rq1_participation_results}). Qualitative cases show that unverified bot creation and AI-generated descriptions sometimes introduced non-viable or hallucinated tasks (P1, Section~\ref{sec:rq3_barriers}). Automated claiming scripts and LLM-generated plans without codebase context also disrupted issue discussions (P2). Meanwhile, among newcomers who resolved GFIs, receiving a formal assignment before submitting the first PR was positively associated with subsequent contributions in both periods (180-day $\text{OR} = 1.38$ and $1.32$)
(Section~\ref{sec:rq2_exp_results}). \textbf{This suggests that explicit task assignment may help newcomers coordinate their work, particularly when more contributors compete for the same issue}~\cite{tan2023mentoring,steinmacher2019letmein}.

Task assignment, however, does not address whether submitted code is reliable. \textbf{Our qualitative cases suggest that the ease of generating patches does not necessarily reduce review effort.} Some well-specified GFIs attracted untested AI-generated PRs or PRs that adopted automated review suggestions without verification, leading to regressions or unmaintained changes (P4 
). Maintainers also reported difficulties in identifying and verifying AI contributions (P5). Given the limitations of automated AI-use detection, relying on coding style or other indirect signals may lead to false accusations, including against non-native English speakers using language-editing tools. \textbf{Contributions from external agents also raise questions about code provenance and licensing.}

Communities adopted different approaches to AI-related challenges. Some sought to preserve the GFI mechanism through AI usage norms, verification checks, and human-first task allocation (S1–S3), consistent with existing guidelines for human involvement in OSS AI development~\cite{hora2026guidelines,hora2026landscape}. Others imposed defensive restrictions. Across 116 GFIs in 8 repositories, we observed restrictions such as eligibility requirements, GFI withdrawal, assignment removal, and mandatory bot-review checklists
~\cite{afroz2026slop,yang2026ban}. \textbf{Such measures may exclude genuine newcomers, weaken the role of assignment in coordinating contributions, or encourage checklist-driven compliance.} We also observed an asymmetry in AI governance: maintainers used AI for task creation, guidance, and triage, while newcomers faced restrictions on AI use and participation. As maintainers noted, automating starter fixes or limiting participation to established contributors may undermine the learning value of GFIs (P6), \textbf{making it harder for newcomers to benefit from the mechanism even after their first contribution.}

\subsection{Continued Contribution and Progression to Regular Tasks}
\label{sec:disc_progression}

Our findings reveal a persistent gap between making an initial contribution and becoming integrated into regular project development. Although both GFI and Non-GFI newcomers experienced lower subsequent merge rates in the GenAI period, GFI newcomers showed no retention advantage over Non-GFI newcomers in either period after accounting for repository differences. They were also consistently less likely to complete subsequent merges through Non-GFI issues (Section~\ref{sec:rq2_ret_results}). This suggests that \textbf{GFIs facilitate initial entry but do not necessarily provide a pathway into sustained project participation}. The bounded technical scope of starter issues~\cite{tan2020first} may partly explain this gap, as completing an entry-level task does not necessarily equip newcomers for broader development work.

The likelihood of continued contribution also varied with the nature of initial contributions. Newcomers whose first PRs involved larger code changes were more likely to continue, whereas those resolving documentation GFIs were less likely to do so (Section~\ref{sec:rq2_exp_results}), aligning with prior suggestions on the limited onboarding value of documentation GFIs~\cite{horiguchi2021onboarding} and prior findings on code-level engagement and implicit mentoring during review~\cite{feng2022implicit}. By contrast, the associations between review interactions and subsequent contribution were mixed and showed limited evidence of systematic changes across periods. \textbf{These findings suggest that onboarding should be evaluated not only by whether newcomers complete their first task, but also by whether that experience prepares them to take on more substantial development work.} As our qualitative cases of unverified submissions and learning erosion also illustrate (P4, P6), maintaining this progression may require attention to the learning opportunities embedded in task design and review, rather than simply facilitating initial task completion (Section~\ref{sec:implications}).

\section{Implications}
\label{sec:implications}

Our findings have implications for different stakeholders involved in OSS onboarding. We outline practical implications for OSS maintainers who govern GFI queues and reviews (Section~\ref{sec:imp_maintainers}), for newcomers and tool builders who navigate and support starter tasks (Section~\ref{sec:imp_newcomers_tools}), and for researchers who evaluate onboarding practices in human--AI development settings (Section~\ref{sec:imp_research}).

\subsection{Curating, Allocating, and Reviewing Good First Issues}
\label{sec:imp_maintainers}

For OSS maintainers, preserving GFIs as newcomer learning opportunities involves four sequential decisions across task curation, onboarding eligibility, claim management, and submission review. Table~\ref{tab:rq3_directions} maps the challenges identified in Section~\ref{sec:rq3_barriers} to proposed maintainer practices grounded in the mechanism-preserving responses observed in Section~\ref{sec:rq3_responses}, offering targeted alternatives to defensive restrictions that exclude genuine first-time contributors.

\begin{table}[t]
  \centering
  \scriptsize
  \setlength{\tabcolsep}{3.5pt}
  \caption{Observed GFI Challenges and Proposed Maintainer Practices Across the GFI Workflow}
  \label{tab:rq3_directions}
  \begin{tabularx}{\linewidth}{>{\raggedright\arraybackslash}p{2.6cm} >{\raggedright\arraybackslash}p{3.4cm} >{\raggedright\arraybackslash}X}
    \toprule
    Maintainer Decision & Challenge Observed in RQ3 & Proposed Practice \\
    \midrule
    Verify an AI-drafted task before labeling & P1: Low-quality AI-generated tasks & Check referenced file paths, APIs, reproduction details, and contributor assignment permissions before applying the GFI label (preventing hallucinations and bot lockouts such as \texttt{talawa-api\#4250}). \\
    \addlinespace[2pt]
    Reserve designated learning tasks for newcomers & P3: Coding agents crowding out newcomer opportunities; P6: Erosion of GFIs' learning value & State explicit human-learning boundaries on GFIs (S1a, \texttt{gleam\#5368}, \texttt{numba\#10408}), remove the GFI label before delegating issues to coding agents, and prioritize active newcomer PRs over competing agent PRs (S2a, \texttt{cbioportal\#11924}). \\
    \addlinespace[2pt]
    Confirm and maintain legible claims & P2: Claiming noise and disorder & Publish concise claiming rules, confirm formal assignment for responsive newcomers (S2a, \texttt{JabRef\#15560}), and unassign or close inactive and spam claims based on observed behavior (S2c, \texttt{airflow\#59358}) rather than eliminating assignment. \\
    \addlinespace[2pt]
    Review contributor understanding and verification & P4: Increased review burden from unverified AI submissions; P5: Challenges in identifying and verifying AI contributions; P6: Erosion of GFIs' learning value & Require reproducible local test evidence or documentation builds (S1b, \texttt{grafana/k6\#5174}, \texttt{airflow\#66986}) and brief template disclosure fields (S1c, \texttt{terraform-provider-aws}) rather than account-tenure or mechanical bot-review gates. \\
    \bottomrule
  \end{tabularx}
\end{table}

For AI-assisted task creation, \textbf{maintainers should verify task quality before opening issues to newcomers}. Checking referenced files and APIs, reproduction steps, and assignment permissions can prevent hallucinated specifications and automation-related lockouts (P1). 
This also highlights the need to audit maintainer-side automation, rather than placing the burden of AI-related risks solely on newcomers.

For task allocation, \textbf{maintainers should distinguish learning opportunities from routine tasks suitable for autonomous agents}. Issues intended for newcomer learning can retain the GFI label, whereas those delegated to coding agents can have the label removed before agent invocation. Checking existing claims and PR activity can also prevent agents from preempting active newcomers. When competing agent and human PRs arise, prioritizing feedback for the newcomer and avoiding redundant agent contributions can help preserve the learning value of the task (P3, P6). 

For claim management, \textbf{the goal should be to make participation predictable without making assignment inaccessible}. This is particularly important given the increase in multi-author competition (Section~\ref{sec:rq1_participation_results}) and automated claiming noise (P2). Rather than abandoning assignment altogether, 
maintainers can clarify claiming expectations, confirm assignments for newcomers who demonstrate engagement, 
and remove inactive or spam claims based on observed behavior (S2c). 
Hidden prompt instructions may help flag automated submissions (S2b), 
but their effectiveness can diminish once discovered. 
\textbf{Transparent rules and timely human triage therefore offer a more sustainable basis for managing claims.}

Finally, PR review should focus on \textbf{whether contributors understand and can verify their changes, rather than on their account history or presumed use of AI}. Tenure thresholds, 
prior-contribution requirements, 
and mandatory bot-approval checklists 
may exclude genuine newcomers without ensuring contribution quality. Instead, maintainers can request brief explanations of implementation decisions, reproducible test evidence or documentation builds (S1b), and lightweight AI-use disclosures (S1c). Such practices emphasize demonstrated understanding and verifiability over stylistic judgments, which may falsely flag contributions from non-native English speakers (P5). They are also consistent with maintainer preferences and existing OSS AI policies~\cite{afroz2026slop,hora2026guidelines,hora2026landscape}.

\subsection{Helping Newcomers Choose and Complete a Task}
\label{sec:imp_newcomers_tools}


For OSS newcomers, choosing a GFI requires understanding not only its technical requirements but also its coordination context. Given increased multi-author competition (Section~\ref{sec:rq1_participation_results}) and coding-agent activity (P3), \textbf{newcomers should check project AI policies, claiming rules, current assignments, and related human or agent PRs before starting work, and follow project-specific claiming procedures rather than submitting unsolicited implementation plans} (P2). During implementation, \textbf{GenAI can serve as a learning aid rather than a substitute for understanding and verification}. Newcomers can use it to navigate unfamiliar code and interpret review feedback while independently testing changes, inspecting generated code, and disclosing AI assistance according to project guidelines. These practices reflect the self-regulation that helped sustain reviewer trust in our observed cases (S3). Newcomers can also contribute to community governance by stepping back from contested tasks, completing work left behind by closed AI PRs, and participating in discussions of repository AI policies.

Onboarding and recommendation tools can further support newcomers by making task availability, coordination, and verification context visible when they choose and work on tasks. Existing GFI identification and recommendation approaches, such as RecGFI~\cite{xiao2022recgfi}, GFI-Bot~\cite{he2022gfibot}, and PFIRec~\cite{xiao2023pfirec}, primarily rely on issue content, repository attributes, and contributor histories, with limited consideration of ongoing task contention. \textbf{Incorporating live coordination signals}, including active claims, assignments, open human or agent PRs, maintainer responsiveness, and repository AI policies, could help newcomers identify tasks that are both suitable and genuinely available. Beyond task recommendation, OSS AI mentoring assistants~\cite{tan2025aimentor} and repository interfaces could support local verification before PR submission and recommend related Non-GFI tasks after a first merge (Section~\ref{sec:rq2_ng_results}), helping newcomers progress from initial contributions toward regular development.

\subsection{Evaluating Onboarding Practices in Future Research}
\label{sec:imp_research}

Future studies evaluating onboarding interventions, such as claim confirmation policies, newcomer-reserved task queues, and verification templates, could \textbf{consider the full newcomer onboarding funnel rather than merge outcomes alone}. Focusing only on merged contributors overlooks entry-stage acceptance declines (Section~\ref{sec:rq1_acceptance_results}), while ignoring within-repository Non-GFI baselines and repository differences may conflate project popularity with GFI retention and obscure progression to regular tasks (Sections~\ref{sec:rq2_ret_results} and \ref{sec:rq2_ng_results}). Within-project longitudinal or quasi-experimental studies could therefore track applicant volume, unmerged attempts, subsequent effective merges, and transitions to Non-GFI tasks over consistent follow-up periods. This would help distinguish interventions that improve newcomer preparation from restrictive practices that increase apparent success by deterring genuine entrants.

Future research could also \textbf{combine repository-level behavioral traces with direct accounts of human--AI collaboration}. Public repository histories capture only observable AI signals and dedicated agent accounts (4.40\% of GenAI-period GFIs in Section~\ref{sec:rq3_prevalence}), leaving much undisclosed LLM use unobserved. Combining large-scale agentic PR datasets~\cite{li2025aiteammates} with interviews and opt-in development records from maintainers, continuing contributors, and unsuccessful first-time applicants could reveal how AI use shapes onboarding beyond publicly visible traces. In particular, such studies could examine why newcomers abandon contested or change-requested PRs and which mentoring and verification practices support progression into regular project development.

\section{Threats to Validity}
\label{sec:threats}

\subsection{Construct Validity}
\label{sec:threats_construct}

Our operational definitions determine which contributors and tasks are included in the measures. Defining newcomers as contributors with no prior commits on the target repository's default branch follows established commit-based identification approaches~\cite{tan2020first}. For 9.3\% of commits, author-to-account matching relied on author names or email prefixes, potentially misclassifying returning developers with unlinked identities as newcomers. Identifying starter tasks exclusively through the canonical \texttt{good first issue} label, including events recorded before label renaming, ensures consistent task semantics across repositories. However, this choice excludes alternative beginner labels, such as \texttt{beginner} and \texttt{easy}~\cite{tan2020first}, as well as a small fraction of labeled issues without recorded labeling timestamps. Our rule-based classification of GFI task categories also leaves approximately 12\% of issues categorized as \emph{unknown}.

Our subsequent measures capture observable repository outcomes and public AI-related signals, rather than complete contributor trajectories or private tool usage. Identifying effective merges through default-branch history, merged status, or explicit PR-number references in default-branch commits~\cite{gousios2014pullbased} may miss manual merges without PR references. Measures of subsequent effective merges do not capture participation outside merged PRs or contributions to other repositories. Similarly, our regular-task transition measure requires an explicit link to a Non-GFI issue. Multi-author PR counts and code change size are behavioral proxies for contention and effort, respectively, rather than direct measurements of these constructs. For bot filtering, GitHub's \texttt{Bot} account type identifies GitHub App bot accounts but cannot automatically detect automation operating through standard \texttt{User} accounts~\cite{chidambaram2024rabbit}. We examine such user-typed agent accounts observed in issue threads qualitatively in Section~\ref{sec:rq3}. Finally, the 4.40\% prevalence reported in Section~\ref{sec:rq3} captures GFIs with \emph{observable} AI-related signals, including policy templates, disclosures, reviewer disputes, and verified bot or coding-agent accounts, rather than actual AI tool usage. Template reminders and unconfirmed stylistic suspicions may occur without LLM use, whereas silent private LLM assistance~\cite{xiao2026selfadmitted} and human-submitted agent patches without explicit markers~\cite{li2025aiteammates} remain unobservable.

\subsection{Internal Validity}
\label{sec:threats_internal}

Our longitudinal comparisons define the Pre-GenAI and GenAI periods using calendar milestones rather than individual contributors' actual adoption of AI tools. Consequently, concurrent ecosystem changes, such as seasonal onboarding programs (e.g., Hacktoberfest and Google Summer of Code) and GitHub platform updates, may also contribute to observed cross-period differences. We address repository heterogeneity and right censoring through several design choices. These include excluding a six-month transition window, using same-repository Non-GFI baselines, and applying repository fixed-effects or stratified models. We also account for censoring according to each analysis: a uniform 365-day observation window for GFI resolution, censoring at issue closure or the June 30, 2026 cutoff for post-labeling first response, and survival estimation complemented by complete 180-day and 365-day observation windows for subsequent contributions. Nevertheless, unobserved selection into pre-PR issue assignment or coding-agent task delegation may remain. Thus, our estimates capture statistical associations rather than causal effects.

Our qualitative findings are also subject to retrieval and sampling limitations. Although we iteratively refined the retrieval lexicon and verified AI account list through exploratory sampling and corpus-wide screening, informal expressions and newly emerging tool names may still be missed. Since discussions were collected retrospectively after the observation cutoff, spam comments deleted or hidden by maintainers and activity from suspended accounts are absent from our corpus. During manual relevance screening, which narrowed 2,790 candidate records to 2,499 relevant records across 1,623 coded GFI threads, we inspected representative threads to assess standardized bot messages and recurring templates, while reviewing ambiguous human-authored records in their full thread context. Consistent with Section~\ref{sec:rq3_coding}, the first two authors conducted a collaborative, iterative reflexive thematic analysis~\cite{braun2006thematic}, developing and refining challenge and governance categories through joint discussion and evidence checks. Rather than relying on inter-rater agreement statistics, which assume independent coding against a fixed codebook, we support the auditability of this collaborative process by providing all retrieved candidate records, exclusion rationales, and case-level theme records in our replication package.

\subsection{External Validity}
\label{sec:threats_external}

Our repository screening yielded 437 manually verified OSS projects on GitHub. Eligible projects had more than 100 stars, at least 15 GFIs in each study period, and at least 25 newly created PRs in every six-month interval of both periods. Candidate retrieval also required repositories to retain their \texttt{good first issue} label object at data collection time, excluding six otherwise eligible projects that had deleted this label. These criteria limit the generalizability of our findings primarily to established, continuously active GitHub software projects with sustained GFI usage across both periods. The findings may not extend to smaller or nascent repositories, non-software projects, projects that discontinued or deleted their GFI labels, or communities hosted on other platforms.

Our qualitative dataset also exhibits substantial organizational concentration: two repositories from \texttt{PalisadoesFoundation} account for 716 of the 1,623 AI-related GFIs, largely due to automated \texttt{coderabbitai} issue creation and templated governance rules. To distinguish broad theme presence from organization-specific volume, Section~\ref{sec:rq3_results} reports counts both overall and after excluding Palisadoes (907 GFIs across 169 repositories). All six challenges and three governance strategies remain represented in the non-Palisadoes projects, suggesting that these themes are not solely attributable to one organization. However, their frequencies vary considerably across communities, particularly for low-quality AI-generated tasks (P1), which decline from 356 GFIs overall to 11 GFIs across 9 repositories after excluding Palisadoes. Finally, coding agents, repository policies, and platform features continue to evolve rapidly. Our findings therefore characterize the relationship between automation and onboarding governance within the observation window ending June 2026, rather than establishing patterns that will necessarily persist.

\section{Conclusion}
\label{sec:conclusion}

Generative AI is reshaping OSS development, raising questions about whether GitHub's GFI mechanism can continue to support newcomer onboarding. We examine this question through longitudinal analyses of 437 GitHub repositories, using same-repository Non-GFI tasks as a baseline, and qualitative analysis of 36,910 GenAI-period GFIs.
Our findings reveal a growing gap between newcomer participation and successful onboarding. Although newcomers continue to submit and resolve GFIs, task supply declines, competition increases, and the initial PR acceptance advantage of GFIs over Non-GFI tasks reverses. GFIs also provide no retention advantage, and newcomers remain less likely to progress to regular tasks. Our qualitative analysis identifies six challenges across the GFI lifecycle and three governance strategies: explicit AI usage norms, human-first task allocation, and contributor self-regulation and co-governance. However, defensive measures such as eligibility requirements and GFI withdrawal may further restrict newcomer participation.
These findings highlight the need to rethink OSS onboarding in the GenAI era. This study provides empirical evidence of how AI reshapes newcomer participation and community governance, informing efforts to preserve meaningful opportunities for human newcomers.



\section*{Data Availability}
To support replication and future research, we make our data, analysis scripts, and qualitative coding records publicly available at \url{https://doi.org/10.5281/zenodo.25092855}.

\bibliographystyle{ACM-Reference-Format}
\bibliography{references}


\end{document}